\documentclass[10pt,twocolumn,a4paper]{article}

\usepackage[utf8]{inputenc}
\usepackage[margin=1.15cm,top=1.15cm,bottom=1.15cm]{geometry}
\usepackage{newtxtext,newtxmath}
\usepackage{amsmath}
\usepackage{booktabs}
\usepackage{tabularx}
\usepackage{array}
\usepackage{makecell}
\usepackage{graphicx}
\usepackage{caption}
\usepackage{subcaption}
\usepackage{microtype}
\usepackage{cite}
\usepackage{setspace}
\usepackage[colorlinks=true,linkcolor=blue,citecolor=blue,urlcolor=blue]{hyperref}

\title{\vspace{-1.2em}\textbf{\Large When Does Sepsis Prediction Precede Treatment?\\ Retrospective Onset Mechanics, EHR Timelines, and Bedside Alert Workload in ICU Benchmarks}}

\author{
    \textbf{Alireza Shayan}, BSc, MSc Candidate$^{1}$, \quad \textbf{Somayeh Afrasiabi}, PhD$^{1,*}$ \\[0.35em]
    $^{1}$Department of Computer Science and Engineering \& IT,\\
    School of Electrical and Computer Engineering, Shiraz University, Shiraz, Iran \\[0.25em]
    \textbf{Author Emails:} AS (\texttt{Ali404@hafez.shirazu.ac.ir}, \texttt{alirshayan@gmail.com}) \\
    $^{*}$Corresponding Author: Somayeh Afrasiabi (\texttt{afrasiabi@shirazu.ac.ir}) \\[0.2em]
    {\small \textbf{Code \& Evaluation Repository:} \url{https://github.com/AlieShayan/Sepsis-Onset-Timing-Paradox}}
}

\date{}

\begin{document}

\twocolumn[{%
\begin{@twocolumnfalse}
\maketitle

\begin{abstract}
\noindent\textbf{Objectives:} To evaluate how surveillance coverage, clinical-process anchors, and alert workload constraints govern estimated performance and evaluability in sepsis early warning.

\vspace{0.25em}
\noindent\textbf{Materials and Methods:} Using MIMIC-III as a reproducible benchmark substrate spanning an inter-era EHR vendor transition from CareVue (2001--2008 development) to MetaVision (2008--2012 prospective-replay audit; 8,254 first stays; 97,700 windows; prevalence 0.694\%) plus MIMIC-IV v3.1 replication ($N=1,596$; 69.61\% eMAR-confirmed with tracked fallbacks), we evaluated 8 predictive architectures during hours 19--30. We formalized an operational cascade, audited 24-class antimicrobial timestamps, and evaluated alert frontiers under explicit chronological hourly 12-hour refractory lockout at budgets of 5, 10, and 20 episodes/100 patient-days.

\vspace{0.25em}
\noindent\textbf{Results:} Among 408 operational Sepsis-3 stays ($S=1$), 257 (63.0\%) developed onset after hour 36 ($V=0$). Among 151 covered stays ($V=1$), 100 (66.2\%) were first-bin assigned ($T_{\mathrm{susp}} - T_{\mathrm{S3}} \in [24\mathrm{h}, 25\mathrm{h})$), structurally guaranteeing pre-suspicion eligibility; 50 of the remaining 51 were also eligible ($O=1$: 150/151, 99.3\%); 22.24\% (355/1,596) of MIMIC-IV stays similarly clustered within $[23, 25]\mathrm{h}$. Filtered 24-class systemic prescriptions ($T_{\mathrm{Rx,start}}$) yielded definite pre-treatment eligibility in 68/151 covered stays (45.0\%; cohort bounds $[68, 111]/408 = [16.7\%, 27.2\%]$, 43 indeterminate) and $[64, 65]/1,596$ ($[4.01\%, 4.07\%]$) in MIMIC-IV. Across the restored uniform pre-antimicrobial risk set ($\mathcal{R}_0^{\mathrm{Rx}}$: 4,548 active stays, 68 covered sepsis stays, 279 positive windows), deep sequence models lost their canonical advantage over Random Forest (BiMamba SSM AUROC 0.6158, Mask-Aware Transformer 0.5574 vs.\ Random Forest 0.6308). At 10 alert episodes/100 patient-days ($K=407$ emitted alerts), BiMamba SSM and LightGBM each detected 7 distinct patients ($D=1$), yielding episode PPV 1.72\% (7/407, NNE 58.1), covered sensitivity 4.64\% (7/151), and population yield 1.72\% (7/408), while pre-treated controls consumed 52.3\%--59.7\% of alerts.

\vspace{0.25em}
\noindent\textbf{Discussion:} Evaluability and lead-time estimates depend fundamentally on protocol coverage and process-anchor definitions.

\vspace{0.25em}
\noindent\textbf{Conclusion:} Sepsis predictive evaluations must report protocol coverage, distinguish structurally induced eligibility from biological lead time, and benchmark under explicit bedside workload constraints.

\vspace{0.25em}

\vspace{0.4em}
\noindent\textbf{Lay Summary:} Machine learning systems designed to provide early warnings for sepsis in intensive care units are frequently evaluated using historical health records that assume alarms could have alerted doctors hours before treatment began. In this study, we audited 8,254 ICU stays and eight AI architectures to examine how real-world clinical timelines affect early warning accuracy. In our implementation, many episodes were assigned an onset roughly 24 hours before the selected suspicion timestamp because of the retrospective labeling rules rather than earlier detection of physiological deterioration. Furthermore, when medication records only record calendar dates rather than minute-by-minute administration, determining whether an alarm arrived before treatment becomes highly uncertain. Finally, when we limited alerts to a prespecified low-volume scenario (10 alert episodes per 100 patient-days), the tested models detected fewer than 2\% of incident cases under the restricted monitoring schedule, equivalent to approximately 58 simulated alert episodes per timely detected case. These results highlight the critical need to evaluate healthcare AI under realistic clinical workflows and bedside workload limits.
\end{abstract}
\vspace{0.4em}
\end{@twocolumnfalse}
}]

\section{Introduction}

\subsection{Background and Significance}
Sepsis remains a leading cause of critical illness, inpatient mortality, and healthcare expenditure globally~\cite{singer2016sepsis,seymour2016assessment}. Clinical treatment urgency depends critically on presentation: Surviving Sepsis Campaign guidelines recommend immediate antimicrobial therapy (ideally within 1 hour) for septic shock, and rapid diagnostic assessment for sepsis without shock~\cite{evans2021surviving,kumar2006duration}. To support prompt intervention, informatics research has developed numerous machine learning (ML) early-warning models, frequently reporting AUROC values between 0.80 and 0.88 ahead of consensus onset~\cite{moor2021early}. However, published ICU prediction studies differ substantially in outcome definitions, temporal alignment, and evaluation designs; reported AUROCs should not be interpreted as directly comparable measures of deployment readiness, even across deep learning architectures evaluated in multi-center international cohorts~\cite{moor2023predicting} or broad methodological reviews~\cite{wang2025methodological}. Prior MIMIC-III analyses demonstrate that operational onset definitions can shift measured performance more than changing model class~\cite{cohen2024subtle}. Time-sensitive sepsis benchmarks have also incorporated utility functions that reward and penalize alerts by timing~\cite{reyna2020early}, reinforcing the need to report explicit temporal evaluation rules.

Clinical evaluations report heterogeneous performance~\cite{wong2021external,adams2022prospective}, while clinician-vignette studies show discrepancies between operational onset labels and recommended treatment timing~\cite{weissman2024sepsis}. External validation of the original Epic Sepsis Model demonstrated that hospitalization-level and prediction-level workload estimates are not interchangeable, emphasizing the need to declare the exact evaluation unit~\cite{wong2021external}. Prospective evaluations of early-warning systems such as TREWS found associations between timely alert confirmation and improved outcomes among patients identified prior to antibiotics~\cite{adams2022prospective,henry2022factors}; however, observational clinician responses support potential clinical utility without establishing randomized causal efficacy~\cite{adams2022prospective}. Furthermore, ICU clinicians already encounter substantial alarm exposure~\cite{drew2014insights}; repeated nonactionable alerts contribute to alert fatigue and lower adoption~\cite{ancker2017effects,paine2016systematic}.

Recent evaluations of sepsis early warning before clinical intervention present divergent findings. Kamran et al.~\cite{kamran2024evaluation} reported a severe decline in Epic model AUROC (0.62 to 0.47) when excluding predictions following clinical recognition. Conversely, Dutta et al.~\cite{dutta2026performance} demonstrated preserved discrimination under certain pre-clinical action definitions across nine hospitals. Do et al.~\cite{do2026continuous} further showed that continuous surveillance and alert silencing rules fundamentally alter clinical workload across health systems. Addressing label contamination and circularity in sepsis definitions, Schamoni et al.~\cite{schamoni2019leveraging} emphasized that clinical recognition anchors require explicit separation from physiological deterioration. Furthermore, clinical database timestamps carry inherent recording latency, clock drift, and temporal coarsening~\cite{vandervegt2022timing}. This literature indicates that pre-intervention performance does not follow a uniform collapse, but depends on how onset labels, clinical-process anchors, and evaluation units are constructed. Crucially, auditing published benchmarks requires examining the open, schema-documented computational substrate on which consensus phenotyping rules and prediction pipelines are routinely reproduced. We therefore evaluate MIMIC-III not to propose a deployable predictive model, but to isolate how retrospective onset conventions, timestamp resolution, and surveillance eligibility shape apparent early warning before cross-institutional variance is introduced.

These findings motivate the central question of this study: \textit{Why do estimates of pre-clinical action opportunity and alert performance diverge across evaluation designs?} We formalize an operational evaluation audit framework across four distinct cascade stages ($S \to V \to O \to D$):
\begin{itemize}
    \setlength{\itemsep}{0pt}
    \setlength{\parsep}{0pt}
    \setlength{\parskip}{0pt}
    \item \textbf{Incident Target Sepsis ($S$):} Study-defined operational Sepsis-3 onset ($S=1$).
    \item \textbf{Surveillance Protocol Coverage ($V$):} Scheduled monitoring intervals, showing that 63.0\% of episodes develop onset after surveillance ends.
    \item \textbf{Clinical-Process Anchors ($O$):} Evaluability relative to clinical suspicion ($T_{\mathrm{susp}}$) vs.\ filtered 24-class antimicrobial order proxies ($T_{\mathrm{Rx,start}}$), proving that high pre-suspicion opportunity ($150/151$, 99.3\%) is largely an algebraic artifact of the discrete 24-hour lookback in first-bin assigned cases ($100/151$, 66.2\%), whereas definite pre-antimicrobial eligibility narrows to $68/151$ (45.0\%; cohort interval $[68, 111]/408 = [16.7\%, 27.2\%]$).
    \item \textbf{Emitted-Alert Workload Constraints ($D$):} Operational alert budgets (5, 10, 20 episodes/100 patient-days) with explicit hourly 12-hour suppression, including observed population yield of 1.72\% [7/408] at 10 episodes/100 surveillance patient-days and 3.68\% [15/408] at 20.
\end{itemize}

\section{Materials and Methods}

\subsection{Study Design and Cohort Definition}
We structured development and evaluation as an inter-era EHR vendor-transition audit using MIMIC-III (v1.4)~\cite{johnson2016mimiciii}: CareVue-era candidate stays (2001--2008; $N=12,964$ stays; $10,371$ train, $2,593$ validation; $1,687$ incident sepsis) supported upstream development, whereas MetaVision-era stays (2008--2012; $N=8,254$ analyzed first adult ICU stays; $9,732$ candidates; $1,886$ sepsis) supported prospective-replay auditing across documentation and timestamping transitions within one institution. Adult first ICU stays with $\text{LOS} \ge 4\text{h}$ excluding Cardiac Surgery Recovery Unit (CSRU) admissions were included; for non-sepsis controls ($N=7,846$), the upstream window generator allocated up to 12 hourly decision bins under $\min(12, \lfloor\text{LOS}\rfloor)$ (7,666 stays received all 12 bins [$91,992$ windows]; 180 stays with $\text{LOS} \in [4.0\text{h}, 11.96\text{h}]$ received 4--11 bins [$1,435$ windows, right-censoring 725]). In sensitivity analysis restricting to stays physically hospitalized throughout surveillance ($\text{LOS} \ge 30\text{h}$; $N=5,231$ stays, $62,149$ windows), all discrimination rankings and audit conclusions remained unchanged. Stays with community-onset sepsis ($T_{\text{S3}} \le 0\text{h}$) or developing sepsis during pre-surveillance ($0 < T_{\text{S3}} \le 19\text{h}$, $N=1,478$) were excluded, yielding the 8,254 test stays ($408$ incident sepsis, $7,846$ controls). Historical sensitivity analyses evaluated $N=3,581$ incident sepsis stays partitioned into CareVue-only ($1,687$), MetaVision-only ($1,886$), and transitional stays bridging both systems ($8$), and cross-database replication evaluated MIMIC-IV v3.1~\cite{johnson2023mimiciv} ($N=1,596$ incident sepsis stays: $69.61\%$ [$1,111/1,596$] confirmed via \texttt{hosp/emar.csv.gz} + deduplicated \texttt{emar\_detail.csv.gz}, $21.93\%$ [$350/1,596$] \texttt{prescriptions.csv.gz} fallback, and $8.46\%$ [$135/1,596$] $T_{\mathrm{susp}}$ fallback). Reporting follows TRIPOD+AI and STROBE recommendations~\cite{collins2024tripod,vonelm2007strobe}.

Surveillance was evaluated under a prespecified second-day protocol: predictions were generated at 12 scheduled hourly decision bins $[t-1, t]$ for $t \in \{19, 20, \dots, 30\}$ hours post-admission (4,070.8 patient-days of surveillance volume). Stays were censored at Sepsis-3 onset ($N=110$ stays, 623 windows) or EHR telemetry cessation ($N=180$ control stays, 725 windows). Cohort derivations, exclusions, feature dictionaries, and executable definitions are detailed in the Supplementary Methods.

\subsection{Outcome Definition and Operational Clocks}
Sepsis was defined according to a study-specific operational adaptation of Sepsis-3 criteria~\cite{singer2016sepsis,seymour2016assessment}: an acute increase in Sequential Organ Failure Assessment (SOFA) score $\ge 2$ points over baseline. In the frozen study implementation, baseline SOFA was defined as the minimum total SOFA observed in the 24-hour interval preceding the selected suspicion anchor ($t \in [T_{\mathrm{susp}} - 24\mathrm{h}, T_{\mathrm{susp}}]$, assumed 0 if unmeasured). Sepsis-3 onset was identified when total SOFA increased by $\ge 2$ points above $\text{SOFA}_{\text{base}}$ within the clinical search window $[T_{\mathrm{susp}} - 24\text{h}, T_{\mathrm{susp}} + 12\text{h}]$ relative to suspected infection (defined as blood culture specimen collection paired with systemic antimicrobial prescription orders; detailed in Supplementary Section S1.5). Because $\text{SOFA}_{\text{base}}$ is determined retrospectively across the candidate lookback, for first-bin episodes near $T_{\mathrm{susp}}-24\mathrm{h}$, the minimum can occur after assigned onset if organ dysfunction subsequently resolves; this identifies the first qualifying bin relative to a retrospective search-window minimum rather than an observed increase from a pre-ICU baseline; an alternative antecedent-baseline sensitivity analysis was not performed. In the MIMIC-III database, antimicrobial timing derives from recorded prescription scheduling dates (\texttt{prescriptions.\allowbreak startdate}), which represent medication order records rather than electronically verified bedside administration timestamps. While MetaVision records minute-resolved intravenous infusions in \texttt{inputevents\_mv}, we intentionally audit the date-coarsened \texttt{prescriptions} table without constructing an ad-hoc composite anchor: order records reflect standard benchmark practice, preserve compatibility with CareVue cohorts, capture oral and ward orders omitted from continuous infusion tables, and isolate the specific timestamp uncertainty intrinsic to retrospective order records.

\begin{figure*}[t]
    \centering
    \includegraphics[width=0.64\textwidth]{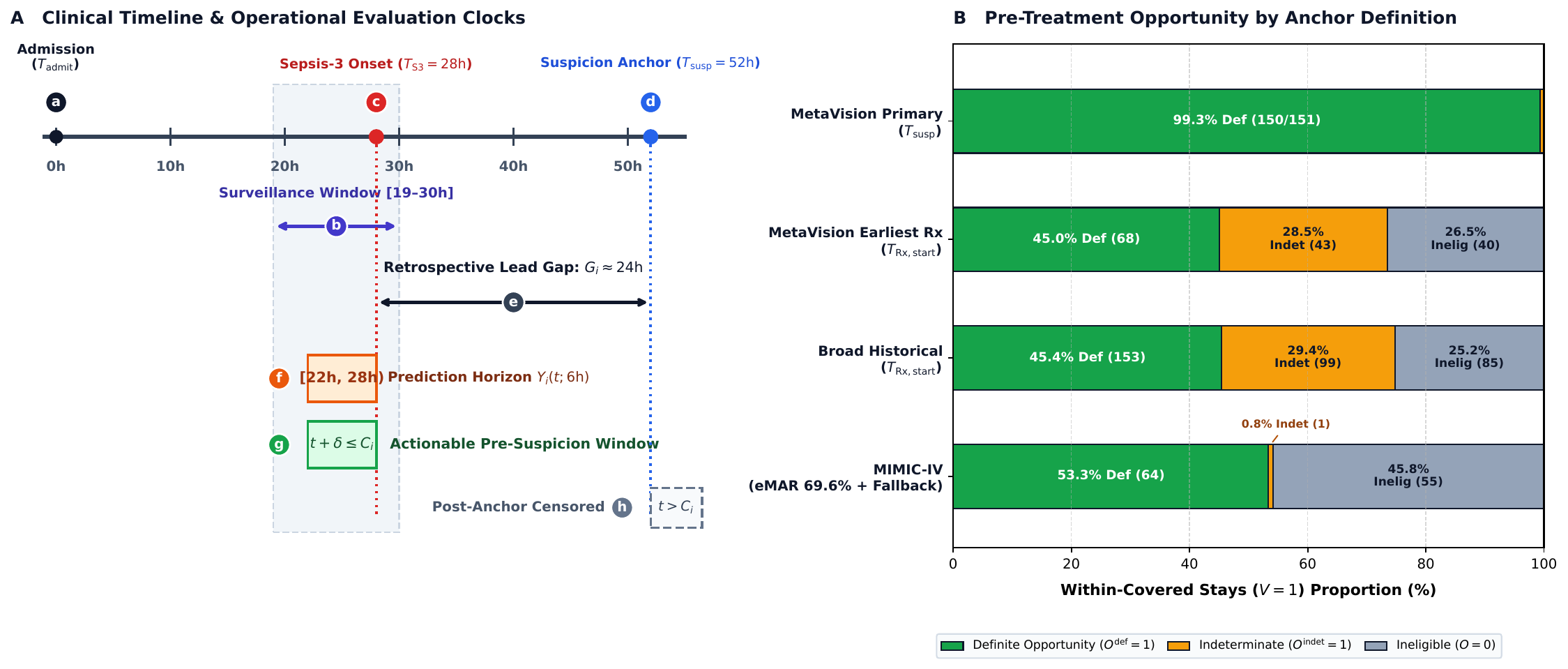}
    \caption{\textbf{Operational Clocks and Anchor-Dependent Evaluation Eligibility in the MIMIC-III MetaVision Cohort.} Panel A: Clinical timeline and evaluation risk sets, designated by milestone markers: 
\textbf{a}, ICU admission reference origin ($t = 0\mathrm{h}, T_{\mathrm{admit}}$); 
\textbf{b}, protocol surveillance monitoring window (hours 19--30 post-admission, comprising 12 discrete hourly decision bins); 
\textbf{c}, operationally assigned consensus Sepsis-3 onset ($T_{\mathrm{S3}} = 28.0\mathrm{h}$; full cohort median 49.0h, surveillance-covered median 28.0h); 
\textbf{d}, clinical suspicion anchor ($T_{\mathrm{susp}} = 52.0\mathrm{h}$, defined per Seymour et al.~\cite{seymour2016assessment} as $\min(T_{\mathrm{abx,pair}}, T_{\mathrm{culture,pair}})$); 
\textbf{e}, retrospective search-window lead gap ($G_i = T_{\mathrm{susp}} - T_{\mathrm{S3}} = 24\mathrm{h} + h\,\operatorname{frac}(x_i) < 25\mathrm{h}$), where retrospective lookback flooring structurally guarantees pre-suspicion eligibility in 67.2\% of incident stays; 
\textbf{f}, 6-hour prediction anticipation horizon ($t \in [22\mathrm{h}, 28\mathrm{h})$, evaluating binary target $Y_i(t; 6\mathrm{h}) = \mathbf{1}\{t < T_{\mathrm{S3}, i} \le t + 6\mathrm{h}\}$); 
\textbf{g}, pre-suspicion anchor-eligible decision window ($t + \delta \le C_i$; 150 of 151 covered stays, 99.3\%, are eligible under $C_i = T_{\mathrm{susp}}$); 
\textbf{h}, post-anchor period ($t > C_i$), representing care processes already initiated and censored from prospective early-warning evaluation. 
Panel B: Within-covered sepsis stays ($V=1$) pre-treatment opportunity proportions under clinical suspicion ($T_{\mathrm{susp}}$, $N=151$ covered of 408), MetaVision 24-class $T_{\mathrm{Rx,start}}$ ($N=151$: 45.0\% definite [$68$], 28.5\% indeterminate [$43$], 26.5\% ineligible [$40$]), Broad Historical MIMIC-III ($N=337$ covered of 3,581: 45.4\% definite [$153$], 29.4\% indeterminate [$99$], 25.2\% ineligible [$85$]), and MIMIC-IV v3.1 ($N=120$ covered of 1,596: 53.3\% definite [$64$], 0.8\% indeterminate [$1$], 45.8\% ineligible [$55$]). 
\textit{Alt-text:} Two-panel diagram displaying schematic timeline clocks designated by callout letters a through h in Panel A, and horizontal bar charts comparing treatment-precedence opportunity across anchors in Panel B.}
    \label{fig:clocks}
\end{figure*}

To resolve temporal precision and event ambiguity without conflating orders, intended start dates, and physical administrations, we track six operational milestones (with ICU admission as the reference origin $t=0$, followed by five operational event clocks; Figure~\ref{fig:clocks}):
\begin{itemize}
    \setlength{\itemsep}{0pt}
    \setlength{\parsep}{0pt}
    \setlength{\parskip}{0pt}
    \item $T_{\text{admit}, i}$: ICU admission timestamp ($t=0$, reference origin).
    \item $T_{\mathrm{Rx,start}, i}$ (also denoted $T_{\mathrm{Rx,antimicrobial}, i}$): Earliest documented 24-class systemic antimicrobial order start date (\texttt{prescriptions.\allowbreak startdate}, calendar date coarsened to midnight 00:00:00, excluding \texttt{DRUG\_TYPE == "ADDITIVE"} and non-systemic routes per Supplementary Section S1.5; matched in 383/408 [93.87\%] MetaVision sepsis stays with median $+5.46\mathrm{h}$ [overall $+8.70\mathrm{h}$ with $T_{\mathrm{susp}}$ fallback], $221/408$ [54.17\%] $\le 19\mathrm{h}$; 3,566/7,846 [45.45\%] controls untreated in $[\text{INTIME}-24\mathrm{h}, \dots)$, 43.60\% full HADM, vs.\ 69.79\% lacking a Sepsis-3 suspicion pair).
    \item $T_{\mathrm{abx,pair}, i}$: Systemic antimicrobial order date participating in the qualifying infection-suspicion pair with blood culture ($[-24\text{h}, +72\text{h}]$ window per Seymour et al.~\cite{seymour2016assessment}).
    \item $T_{\mathrm{culture,pair}, i}$: Blood culture specimen collection timestamp (\texttt{microbiologyevents.charttime}, minute-level precision).
    \item $T_{\mathrm{susp}, i}$: Operational infection-suspicion anchor, defined per Seymour et al.~\cite{seymour2016assessment} as $\min(T_{\mathrm{abx,pair}}, T_{\mathrm{culture,pair}})$.
    \item $T_{\text{S3}, i}$: Operationally assigned Sepsis-3 onset timestamp.
\end{itemize}

When blood culture precedes antimicrobial prescription ($T_{\mathrm{culture,pair}} < T_{\mathrm{abx,pair}}$), $T_{\mathrm{susp}} = T_{\mathrm{culture,pair}} \ne T_{\mathrm{abx,pair}}$. Let $h = 1\text{ hour}$ and define the dimensionless lookback coordinate $x_i = (T_{\mathrm{susp}, i} - 24\text{h} - T_{\text{admit}, i})/h$. The search window evaluates discrete hourly bins relative to admission, starting at integer index $\texttt{baseline\_start\_h}_i = \lfloor x_i \rfloor$ and ending at $\texttt{window\_end\_h}_i = \lfloor(T_{\mathrm{susp}, i} + 12\text{h} - T_{\text{admit}, i})/h\rfloor$. When $\operatorname{frac}(x_i) > 0$, discrete flooring places $\lfloor x_i \rfloor$ up to $<1\text{h}$ earlier than the continuous boundary $T_{\mathrm{susp}} - 24\text{h}$. Because the upper boundary bin is floored, evaluated hours never exceed $T_{\mathrm{susp}} + 12\text{h}$, guaranteeing $T_{\mathrm{susp}, i} - T_{\text{S3}, i} \ge -12.0\text{h}$ (empirical minimum: $-11.21\text{h}$). For episodes where the qualifying SOFA difference $\operatorname{SOFA}(T_{\mathrm{S3}, i}) - \operatorname{SOFA}_{\mathrm{base}, i} \ge 2$ is first identified at the earliest search bin ($N=274/408$, 67.2\% of all incident sepsis; and $100/151$, 66.2\% of surveillance-covered stays)—occurring when organ dysfunction relative to the lookback minimum $\operatorname{SOFA}_{\mathrm{base}}$ is already established at the earliest evaluated bin (where baseline minimum across $[T_{\mathrm{susp}}-24\mathrm{h}, T_{\mathrm{susp}}]$ may occur after the initial bin if dysfunction subsequently improves)—onset is assigned as $T_{\text{S3}, i} = T_{\text{admit}, i} + h\lfloor x_i \rfloor$, yielding the operational lead gap:
\begin{equation}
G_i = T_{\mathrm{susp}, i} - T_{\text{S3}, i} = 24\text{h} + h\,\operatorname{frac}(x_i)
\end{equation}
Because $0 \le \operatorname{frac}(x_i) < 1$ (dimensionless), first-bin-assigned episodes satisfy $24\text{h} \le G_i < 25\text{h}$, with an analytical supremum of $25\text{h}$ (the reported $24.99\text{h}$ is the observed empirical maximum). In these first-bin episodes ($100/151$, 66.2\% of surveillance-covered stays), pre-suspicion opportunity ($t < T_{\mathrm{susp}}$) is algebraically guaranteed for any decision time evaluated prior to onset ($t < T_{\text{S3}} \approx T_{\mathrm{susp}} - 24\text{h}$), and the 2-hour buffer is trivially satisfied (100/100 eligible under both $\delta=0\mathrm{h}$ and $\delta=2\mathrm{h}$). For the remaining 51 non-first-bin covered stays (33.8\%), the median lead gap was 19.3\text{h} (IQR: 7.1--22.0\text{h}; 45 of 51 exhibiting $T_{\mathrm{susp}} > T_{\mathrm{S3}}$). Because evaluated early-warning decisions occur up to 6\text{h} prior to onset ($t < T_{\mathrm{S3}}$), pre-suspicion opportunity holds for 50 of the 51 non-first-bin stays under $\delta=0\mathrm{h}$ (1 ineligible stay, detailed in Supplementary Audit Table) and 49 of 51 under $\delta=2\mathrm{h}$ (2 ineligible stays). Across all 151 covered stays, pre-suspicion eligibility is thus $100 + 50 = 150$, corresponding to $150/151$ (99.3\%) under $\delta=0\mathrm{h}$ and $100 + 49 = 149$, corresponding to $149/151$ (98.7\%) under $\delta=2\mathrm{h}$. Thus, high pre-suspicion opportunity largely reflects this operational retrospective lookback convention rather than independent empirical evidence of unprompted biological warning. Across the full 408 cohort, the median lead gap was $+24.21\text{h}$ (IQR: $22.76\text{h}$ to $24.59\text{h}$; range: $-11.21\text{h}$ to $+24.99\text{h}$). This boundary clustering persists in MIMIC-IV v3.1 ($N=1,596$ incident stays), where 22.24\% ($355/1,596$; median $+24.30\mathrm{h}$) cluster within 1 hour of the 24-hour floor (Supplementary Table S1D).

\subsection{Operational Cascade and Pre-Treatment Risk Sets}
Let $\mathcal{C}$ denote the evaluated test cohort of unique ICU stays ($N = 8,254$), and let $\mathcal{T}_i \subseteq \{19, 20, \dots, 30\}$ denote the set of hourly decision bins evaluated for stay $i$. For patients who never develop operational Sepsis-3 during hospitalization, we set $T_{\text{S3}, i} = \infty$.

The full evaluated early-warning risk set is defined as:
\begin{equation}
\mathcal{R} = \bigl\{ (i, t) : i \in \mathcal{C}, \; t \in \mathcal{T}_i, \; t < T_{\text{S3}, i} \bigr\}
\end{equation}
The binary early-warning prediction target at anticipation horizon $H = 6\text{h}$ is:
\begin{equation}
Y_i(t; H) = \mathbf{1} \bigl\{ t < T_{\text{S3}, i} \le t + H \bigr\}
\end{equation}
In the canonical unconstrained risk set ($\mathcal{R}_{\text{canonical}} = \mathcal{R}$), this definition yields exactly 97,700 evaluated hourly windows, comprising 678 horizon-positive observations ($Y=1$) and 97,022 negative observations ($Y=0$, prevalence $\pi = 0.694\%$).

The four stages of the operational cascade ($S \to V \to O \to D$) are formalized via stay-level indicators: $S_i = \mathbf{1} \{ T_{\text{S3}, i} < \infty \}$, $V_i = \mathbf{1} \{ \exists t \in \mathcal{T}_i : Y_i(t; 6\text{h}) = 1 \}$, $O_i(\delta) = \mathbf{1} \{ \exists t \in \mathcal{T}_i : Y_i(t; 6\text{h}) = 1 \land t + \delta \le C_i \}$, and $D_i(q, \delta) = \mathbf{1} \{ i \in \mathcal{S}_{\text{alerted}}(K) \land Y_i(t_{\mathrm{first}, i}; 6\text{h}) = 1 \land t_{\mathrm{first}, i} + \delta \le C_i \}$.
To isolate clock-dependent selection effects uniformly across cases and controls, we evaluate two censoring risk sets relative to reference clock $C_i$:
\begin{equation}
\mathcal{R}_\delta(C) = \bigl\{ (i, t) \in \mathcal{R} : t + \delta \le C_i \bigr\}
\end{equation}
First, under uniform suspicion-pair censoring ($\mathcal{R}_0, \mathcal{R}_2$; $C_i = T_{\mathrm{susp}, i} = \min(T_{\mathrm{culture,pair}, i}, T_{\mathrm{abx,pair}, i})$ populated uniformly on all 408 sepsis stays [determined by $T_{\mathrm{abx,pair}}$ in 399 stays and culture charttime in 9 stays] and 2,370 paired controls; 5,476 unpaired controls retained with $C_i = \infty$), censoring $t > T_{\mathrm{susp}, i}$ removes 27,501 control windows (2,287 early-suspicion stays plus 113 windows across 21 later-suspicion stays), leaving 65,926 control windows alongside 4,266 sepsis windows (674 positive across 150/151 covered stays, as one covered stay with $T_{\mathrm{susp}} = 24.37\mathrm{h}$ retained 6 negative windows), totaling 70,192 windows across 5,967 stays (prevalence 0.960\%; $\mathcal{R}_2$: 70,129 windows, 663 positive, prevalence 0.945\%). Second, under uniform pre-antimicrobial censoring ($\mathcal{R}_0^{\mathrm{Rx}}, \mathcal{R}_2^{\mathrm{Rx}}$; $C_i = T_{\mathrm{Rx,antimicrobial}, i}$ from Section S1.5 24-class systemic prescriptions within $[\text{INTIME}-24\mathrm{h}, \dots)$, retaining unmatched stays as untreated), excluding pre-treated observations removes 3,485 controls ($\le 19\mathrm{h}$; 41,696 windows), 687 windows across 139 controls treated during surveillance, and 221 sepsis stays ($\le 19\mathrm{h}$), leaving \textbf{68 horizon-positive covered sepsis stays} (279 positive windows: 58 initiating antimicrobials after the window [239 pos] + 10 unmatched [40 pos]) across 4,548 active stays and 52,906 windows (prevalence 0.527\%; $\mathcal{R}_2^{\mathrm{Rx}}$: 4,531 stays, 67 pos stays, 52,542 windows [270 pos, 0.514\%]).

\begin{table*}[t]
\centering
\scriptsize
\setlength{\tabcolsep}{3.5pt}
\caption{\textbf{Cohort Progression and Denominator Accounting Ledger.} Denominators traced from the base test cohort through surveillance eligibility, sepsis onset timing, prediction horizons, and pre-treatment actionability across suspicion ($T_{\mathrm{susp}}$) and 24-class antimicrobial ($T_{\mathrm{Rx,start}} \equiv T_{\mathrm{Rx,antimicrobial}}$) clocks. Historical cohort ($N=3,581$) comprises CareVue-only (1,687), MetaVision-only (1,886), and 8 transitional stays.}
\label{tab:table1}
\begin{tabularx}{\textwidth}{@{}l c c c c X@{}}
\toprule
\textbf{Progression Stage / Cohort Partition} & \textbf{Stays ($N$)} & \textbf{Evaluated Windows} & \textbf{Surveillance Volume} & \textbf{Prev. / Share} & \textbf{Clinical Definition \& Measurement Convention} \\
\midrule
1. Base Prospective-Replay Test Cohort & 8,254 & 97,700 / 99,048 sched. & 4,070.8 pt-days & 100.0\% & Adult first ICU stays ($\text{LOS} \ge 4\text{h}$, excl.\ CSRU); 1,348 unobserved bins (623 onset, 725 $\min(12,\lfloor\text{LOS}\rfloor)$) \\
2. Non-Sepsis Control ICU Stays & 7,846 & 93,427 neg. windows & 3,892.8 pt-days & 95.06\% & 5,476 (69.79\%) lack $T_{\mathrm{susp}}$ pair; 3,566 (45.45\%) zero Section S1.5 Rx in $[\text{INTIME}-24\mathrm{h}, \dots)$ (43.60\% full HADM) \\
3. Operational Sepsis-3 Stays ($S=1$) & 408 & 4,273 (678 pos, 3,595 neg) & 178.0 pt-days & 4.94\% & Blood culture + antibiotic + acute $\Delta\text{SOFA}\ge 2$; full cohort median onset 49.0h \\
\quad 3a. Late-Onset Sepsis (Onset $>36\text{h}$) & 257 & 3,084 neg. windows & 128.5 pt-days & 63.0\% of septic & Onset $>36\text{h}$ (median: 69.0h); anticipation horizon $[T_{\text{S3}}-6, T_{\text{S3}}]$ outside [19, 30] ($V=0$) \\
\quad 3b. Surveillance-Covered ($V=1$) & 151 & 1,189 (678 pos, 511 neg) & 49.5 pt-days & 37.0\% of septic & Onset in [20h, 36h] (median: 28.0h); 150/151 pre-$T_{\mathrm{susp}}$; 68/151 (45.0\%) pre-$T_{\mathrm{Rx,start}}$ \\
4. Canonical Sepsis-3 Risk Set ($H=6\text{h}$) & 8,254 & 97,700 (678 pos / 97,022 neg) & 4,070.8 pt-days & 0.694\% & Full unconstrained risk set ($t \in \mathcal{T}_i, \; t < T_{\text{S3}, i}$) \\
5. Suspicion-Censored Set $\mathcal{R}_0$ ($\delta=0\text{h}$) & 5,967 & 70,192 (674 pos / 69,518 neg) & 2,924.7 pt-days & 0.960\% & Uniform $T_{\mathrm{susp}}$ censoring (5,559 controls + 408 sepsis; 150/151 covered eligible) \\
6. Buffered Suspicion Set $\mathcal{R}_2$ ($\delta=2\text{h}$) & 5,967 & 70,129 (663 pos / 69,466 neg) & 2,922.0 pt-days & 0.945\% & 2-hour suspicion margin ($t + 2\text{h} \le T_{\mathrm{susp}}$); 149/151 covered eligible \\
7. Uniform Pre-Rx Task $\mathcal{R}_0^{\mathrm{Rx}}$ ($\delta=0\text{h}$) & 4,548 & 52,906 (279 pos / 52,627 neg) & 2,204.4 pt-days & 0.527\% & Uniform 24-class $T_{\mathrm{Rx,start}}$ censoring (4,361 controls + 187 sepsis; 68 covered pos stays) \\
8. Buffered Pre-Rx Task $\mathcal{R}_2^{\mathrm{Rx}}$ ($\delta=2\text{h}$) & 4,531 & 52,542 (270 pos / 52,272 neg) & 2,189.2 pt-days & 0.514\% & 2-hour antimicrobial margin ($t + 2\text{h} \le T_{\mathrm{Rx,start}}$); 67 covered pos stays \\
\bottomrule
\end{tabularx}
\end{table*}

Under declared midnight assignment ($a_i = \text{00:00:00}$), 221 of 408 sepsis stays (54.17\%) had filtered 24-class systemic antimicrobial orders at or prior to hour 19 ($T_{\mathrm{Rx,start}} \le 19\mathrm{h}$; median $+5.46\mathrm{h}$ across 383 matched stays, overall $+8.70\mathrm{h}$), leaving 68 covered sepsis stays (279 positive windows) eligible prior to filtered antimicrobial initiation in $\mathcal{R}_0^{\mathrm{Rx}}$ ($\pi = 0.527\%$; vs.\ 58 covered stays and 239 positive windows when excluding the 25 unmatched sepsis stays).

\subsection{Alert-Budget Operating Frontiers and Refractory Policy}
To quantify simulated emitted-alert burden, we evaluated fixed alert budgets $q \in \{5.0, 10.0, 20.0\}$ emitted alert episodes per 100 surveillance patient-days, targeting $K = \operatorname{round}(q \cdot E / 100)$ alert episodes across total surveillance exposure $E = \sum_i h_i / 24 = 4,070.8$ patient-days (yielding $K=204, 407, 814$). An explicit chronological hourly 12-hour refractory lockout simulation (\texttt{simulate\_stay\_refractory\_lockout}) scanned decision bins $t \in \{19, \dots, 30\}$ sequentially per stay, suppressing subsequent alerts for $[t, t+12\mathrm{h})$. Because surveillance spans an 11-hour interval ($t \in \{19, \dots, 30\}$), this 12-hour refractory suppression rule guarantees at most one alert episode per patient stay ($N_{\text{episodes}, i} \le 1$) and is algebraically equivalent to selecting the top $K$ patient stays ranked by their peak surveillance score $\max_{t \in \mathcal{T}_i} s_i(t)$. We report three operational metrics: $\text{Episode PPV} = N_{\text{det}} / K$, $\text{Covered Sensitivity} = N_{\text{det}} / 151$, and $\text{Population Yield} = N_{\text{det}} / 408$, where timely detections $N_{\text{det}}(q, \delta)$ are defined as:
\begin{equation}
\begin{aligned}
N_{\text{det}}(q, \delta) = \sum_{i \in \mathcal{S}_{\text{alerted}}(K)} \mathbf{1} \bigl\{ & S_i = 1 \land Y_i(t_{\mathrm{first}, i}; 6\text{h}) = 1 \\
& \land \; t_{\mathrm{first}, i} + \delta \le C_i \bigr\}
\end{aligned}
\end{equation}
Alerts were selected across the full canonical stream $\mathcal{R}$. Selecting patients by peak score $\max_t s_i(t)$ establishes batch threshold-solving equivalence, with timing adjudicated at first threshold crossing: $t_{\mathrm{first}, i} = \min \{ t \in \mathcal{T}_i : s_i(t) \ge \tau(K) \}$, under deterministic tie-breaking $(-\max_{t} s_i(t), \text{ICUSTAY\_ID}, \texttt{copy\_idx})$. Because surveillance-covered sepsis cases are censored at onset (mean 7.87 evaluated bins, vs 10.47 across all 408 sepsis stays) while controls are observed across a mean of 11.91 bins (12 bins for uncensored controls; 180 controls with $\text{LOS} < 12\mathrm{h}$ lose 725 windows under $\min(12, \lfloor\text{LOS}\rfloor)$), differential stay durations introduce multiple-testing duration bias under peak-score aggregation, as characterized by Do et al.~\cite{do2026continuous}.

\subsection{Predictive Models and Statistical Inference}
We evaluated 8 models across three paradigms: (1) State-Space Models (BiMamba SSM)~\cite{gu2023mamba,gu2022efficiently}; (2) Deep Sequence Transformers (Mask-Aware Clinical Transformer and Baseline Unmasked Transformer); (3) Tabular and Ensemble Baselines (Random Forest, XGBoost, LightGBM, L2 Logistic Regression, and Multi-Model Stacking Ensemble). The 21 features comprised 6 vital signs (heart rate, systolic, diastolic, and mean arterial pressure, respiratory rate, temperature), 2 oxygenation variables (SpO$_2$, FiO$_2$), and 13 laboratory biomarkers (WBC, platelets, hemoglobin, hematocrit, creatinine, BUN, glucose, potassium, lactate, base excess, arterial pH, PTT, AST). Missing values were forward-filled (up to 4h for vitals, 24h for labs) and median-imputed. Following established 20-hour lookback and sequential feature engineering formulations in ICU deep learning~\cite{shayan2025enhanced}, lookback $[t-20\text{h}, t)$ strictly precedes decision time $t$ (pre-admission bin $[-1\text{h}, 0\text{h})$ is evaluated only at $t=19\text{h}$ and zero-masked in sequence models). Tabular models received the $6 \times 21 = 126$ mask-aware summary vector (mean, min, max, last, trend, slope over $[t-20\mathrm{h}, t)$); sequence models processed length-$L=20$ normalized series (42 channels for BiMamba and Mask-Aware Transformer using binary masks $\mathbf{m}_{i,t} \in \{0, 1\}^{21}$; 21 channels for Baseline Transformer). The Stacking Ensemble combined out-of-fold validation predictions from all seven base learners via an L2 logistic meta-learner. BiMamba SSM mean-pooled hidden states across 4 bidirectional layers with linear $O(L)$ scan complexity. We excluded discrete integer heuristics (qSOFA, NEWS2) whose step-function distributions with pervasive ties resist continuous alert-budget tuning, restricting our scope to continuous multivariate ML models.

Uncertainty was quantified using patient-clustered paired bootstrapping ($B=1,000$ resamples). For Procedure B (Empirical Burden-Matched Bootstrap), exposure $E_b = \frac{1}{24}\sum_{i\in b} h_i$, integer alert quota $K_b = \operatorname{round}(q \cdot E_b / 100)$, and resample-specific denominators ($N_{V,b} = \sum_{i \in b} V_i$ for covered sensitivity; $N_{S,b} = \sum_{i \in b} S_i$ for population yield) were dynamically recomputed in each resample. NNE confidence intervals were derived by exact reciprocal transformation from unrounded $\text{PPV}_b$: $\text{NNE}_{\text{low}} = 100 / \text{PPV}_{\text{upper}}$ and $\text{NNE}_{\text{high}} = 100 / \text{PPV}_{\text{low}}$.

\section{Results}

\subsection{Cohort Progression and Denominator Accounting}
Table~\ref{tab:table1} traces all 8,254 ICU admissions through surveillance eligibility, onset timing, lookback horizons, and pre-treatment actionability. Across all 408 operational Sepsis-3 stays, median onset was 49.0h post-admission. Exactly 257 stays (63.0\%; median onset: 69.0h) had clinical onset after hour 36. Under the specified observation schedule and 6-hour horizon, these 257 stays had no evaluated horizon-positive decision time ($V=0$). The remaining 151 stays (37.0\%; median onset: 28.0h) had active protocol surveillance coverage ($V=1$). Of the 151 covered stays, 150 had at least one horizon-positive decision time at or before the selected infection-suspicion anchor (99.3\% within-covered opportunity; 36.8\% of total incident sepsis under $\delta=0\mathrm{h}$; and 149 stays, 98.7\% under $\delta=2\mathrm{h}$).

\subsection{Uniform Suspicion and Pre-Antimicrobial Discrimination Analysis}
Table~\ref{tab:table2} (Panel A) presents discrimination across Canonical Sepsis-3 ($\mathcal{R}$) and Uniform Suspicion-Censored Sets ($\mathcal{R}_0, \mathcal{R}_2$), alongside the restored Uniform Pre-Antimicrobial Risk Set ($\mathcal{R}_0^{\mathrm{Rx}}$; Table~\ref{tab:table2} Panel B). Under uniform suspicion censoring ($T_{\mathrm{susp}}$ populated across sepsis stays and paired controls), discrimination shifted modestly (BiMamba SSM: AUROC 0.6326 canonical vs.\ 0.6433 on $\mathcal{R}_0$, paired $\Delta\text{AUROC} = +0.0107$, 95\% CI: +0.0060 to +0.0175; Stacking Ensemble: 0.6284 vs.\ 0.6351, paired $\Delta\text{AUROC} = +0.0067$), while raw AUPRC (1.209\% to 1.656\%) tracked higher positive prevalence ($\pi=0.694\% \to 0.960\%$, $1.384\times$). Crucially, when restricting evaluation uniformly across cases and controls to pre-antimicrobial windows ($\mathcal{R}_0^{\mathrm{Rx}}$: 4,548 active stays, 68 covered sepsis stays, 52,906 windows, 279 positive windows, $\pi = 0.527\%$; Table~\ref{tab:table2} Panel B), \textbf{deep sequence models lost their advantage over Random Forest}: BiMamba SSM declined from 0.6326 to 0.6158 (95\% CI: 0.5447--0.6828; paired $\Delta = -0.0168$) and Mask-Aware Transformer dropped from 0.5942 to 0.5574 (95\% CI: 0.4842--0.6232; $\Delta = -0.0368$), whereas Random Forest achieved the highest pre-antimicrobial AUROC (0.6308; 95\% CI: 0.5620--0.6989; AUPRC 1.060\%) alongside Stacking Ensemble (0.6222; AUPRC 1.073\%) and $L_2$ Logistic Regression (0.5962).

\begin{table*}[t]
\centering
\scriptsize
\setlength{\tabcolsep}{5pt}
\caption{\textbf{Benchmark Discrimination Across Canonical, Suspicion-Censored ($\mathcal{R}_0, \mathcal{R}_2$), and Uniform Pre-Antimicrobial ($\mathcal{R}_0^{\mathrm{Rx}}$) Risk Sets.} Held-out test point estimates ($B=0$) and 95\% CIs from $B=1,000$ patient-clustered bootstrap resamples (seed 42).}
\label{tab:table2}
\begin{tabular*}{\textwidth}{@{\extracolsep{\fill}}l c c c c@{}}
\toprule
\textbf{Model Architecture / Metric} & \textbf{Canonical Sepsis-3 ($H=6\text{h}$)} & \textbf{Suspicion Set $\mathcal{R}_0$ ($\delta=0\text{h}$)} & \textbf{Buffered Susp. $\mathcal{R}_2$ ($\delta=2\text{h}$)} & \textbf{Paired $\Delta\text{AUROC}$ ($\mathcal{R}_0 - \text{Canon}$)} \\
\midrule
\multicolumn{5}{@{}l}{\textit{\textbf{Panel A: Canonical ($\mathcal{R}$) and Uniform Suspicion-Censored Sets ($\mathcal{R}_0, \mathcal{R}_2$; $T_{\mathrm{susp}}$ clock)}}} \\
\textbf{BiMamba SSM} & 0.6326 (0.5872--0.6733) & \textbf{0.6433} (0.5998--0.6835) & \textbf{0.6447} (0.6002--0.6860) & \textbf{+0.0107} (+0.0060 to +0.0175) \\
\quad \textit{AUPRC} & \textit{1.209\% (0.892--1.769)} & \textbf{\textit{1.656\%}} \textit{(1.235--2.329)} & \textbf{\textit{1.647\%}} \textit{(1.220--2.331)} & --- \\
\textbf{Multi-Model Stacking Ensemble} & 0.6284 (0.5829--0.6699) & 0.6351 (0.5897--0.6771) & 0.6370 (0.5913--0.6799) & +0.0067 (+0.0021 to +0.0137) \\
\quad \textit{AUPRC} & \textit{1.206\% (0.882--1.748)} & \textit{1.621\% (1.207--2.263)} & \textit{1.613\% (1.198--2.255)} & --- \\
\textbf{Random Forest} & 0.6108 (0.5643--0.6535) & 0.6143 (0.5684--0.6575) & 0.6173 (0.5712--0.6612) & +0.0034 (-0.0008 to +0.0101) \\
\quad \textit{AUPRC} & \textit{1.080\% (0.821--1.434)} & \textit{1.470\% (1.138--1.920)} & \textit{1.461\% (1.120--1.916)} & --- \\
\textbf{Mask-Aware Clinical Transformer} & 0.5942 (0.5467--0.6410) & 0.5961 (0.5490--0.6422) & 0.5954 (0.5480--0.6426) & +0.0020 (-0.0024 to +0.0083) \\
\quad \textit{AUPRC} & \textit{1.013\% (0.766--1.303)} & \textit{1.382\% (1.048--1.760)} & \textit{1.365\% (1.032--1.752)} & --- \\
\textbf{Tabular GBDT (XGBoost)} & 0.5670 (0.5208--0.6102) & 0.5643 (0.5186--0.6082) & 0.5652 (0.5192--0.6099) & -0.0027 (-0.0070 to +0.0038) \\
\quad \textit{AUPRC} & \textit{0.977\% (0.739--1.357)} & \textit{1.320\% (1.008--1.817)} & \textit{1.313\% (0.998--1.811)} & --- \\
\textbf{Tabular GBDT (LightGBM)} & 0.5613 (0.5161--0.6026) & 0.5587 (0.5139--0.6010) & 0.5598 (0.5145--0.6033) & -0.0026 (-0.0070 to +0.0038) \\
\quad \textit{AUPRC} & \textit{0.893\% (0.694--1.195)} & \textit{1.222\% (0.957--1.629)} & \textit{1.214\% (0.949--1.630)} & --- \\
\textbf{Logistic Regression (L2)} & 0.5593 (0.5097--0.6048) & 0.5654 (0.5157--0.6107) & 0.5657 (0.5150--0.6127) & +0.0061 (+0.0023 to +0.0116) \\
\quad \textit{AUPRC} & \textit{0.939\% (0.716--1.218)} & \textit{1.337\% (1.012--1.740)} & \textit{1.325\% (1.002--1.731)} & --- \\
\textbf{Clinical Transformer (Baseline)} & 0.5239 (0.4808--0.5653) & 0.5296 (0.4851--0.5712) & 0.5286 (0.4834--0.5705) & +0.0057 (+0.0019 to +0.0110) \\
\quad \textit{AUPRC} & \textit{0.808\% (0.609--1.381)} & \textit{1.147\% (0.857--1.904)} & \textit{1.131\% (0.845--1.894)} & --- \\
\midrule
\multicolumn{5}{@{}l}{\textit{\textbf{Panel B: Uniform Pre-Antimicrobial Risk Set ($\mathcal{R}_0^{\mathrm{Rx}}$: 4,548 stays, 68 pos stays, 52,906 windows, 279 pos, $\pi=0.527\%$)}}} \\
\textbf{Model Architecture} & \textbf{$\mathcal{R}_0^{\mathrm{Rx}}$ AUROC [95\% CI]} & \textbf{$\mathcal{R}_0^{\mathrm{Rx}}$ AUPRC \% [95\% CI]} & \textbf{Paired $\Delta\text{AUROC}$ ($\mathcal{R}_0^{\mathrm{Rx}} - \mathcal{R}$)} & \textbf{Rank ($\mathcal{R} \to \mathcal{R}_0^{\mathrm{Rx}}$)} \\
\midrule
\textbf{Random Forest} & \textbf{0.6308} (0.5620--0.6989) & 1.060\% (0.635--2.030) & +0.0200 (-0.0308 to +0.0721) & \#3 $\to$ \#1 \\
\textbf{Multi-Model Stacking Ensemble} & 0.6222 (0.5529--0.6903) & \textbf{1.073\%} (0.628--2.208) & -0.0061 (-0.0585 to +0.0470) & \#2 $\to$ \#2 \\
\textbf{BiMamba SSM} & 0.6158 (0.5447--0.6828) & 1.039\% (0.597--2.388) & -0.0168 (-0.0675 to +0.0365) & \#1 $\to$ \#3 \\
\textbf{Logistic Regression (L2)} & 0.5962 (0.5258--0.6601) & 0.861\% (0.556--1.297) & +0.0369 (-0.0189 to +0.0880) & \#7 $\to$ \#4 \\
\textbf{Tabular GBDT (XGBoost)} & 0.5699 (0.5039--0.6356) & 0.852\% (0.529--1.600) & +0.0029 (-0.0477 to +0.0574) & \#5 $\to$ \#5 \\
\textbf{Tabular GBDT (LightGBM)} & 0.5656 (0.5024--0.6257) & 0.712\% (0.474--1.122) & +0.0043 (-0.0442 to +0.0575) & \#6 $\to$ \#6 \\
\textbf{Mask-Aware Clinical Transformer} & 0.5574 (0.4842--0.6232) & 0.732\% (0.466--1.161) & -0.0368 (-0.0888 to +0.0164) & \#4 $\to$ \#7 \\
\textbf{Clinical Transformer (Baseline)} & 0.5161 (0.4502--0.5798) & 0.617\% (0.414--0.977) & -0.0079 (-0.0568 to +0.0387) & \#8 $\to$ \#8 \\
\bottomrule
\end{tabular*}
\vspace{0.2em}
\raggedright
\fontsize{6.0pt}{7.2pt}\selectfont
$^*$Paired differences ($\Delta\mathrm{AUROC}$) were calculated from unrounded model predictions prior to display rounding.
\end{table*}

\begin{figure*}[t]
    \centering
    \includegraphics[width=0.64\textwidth]{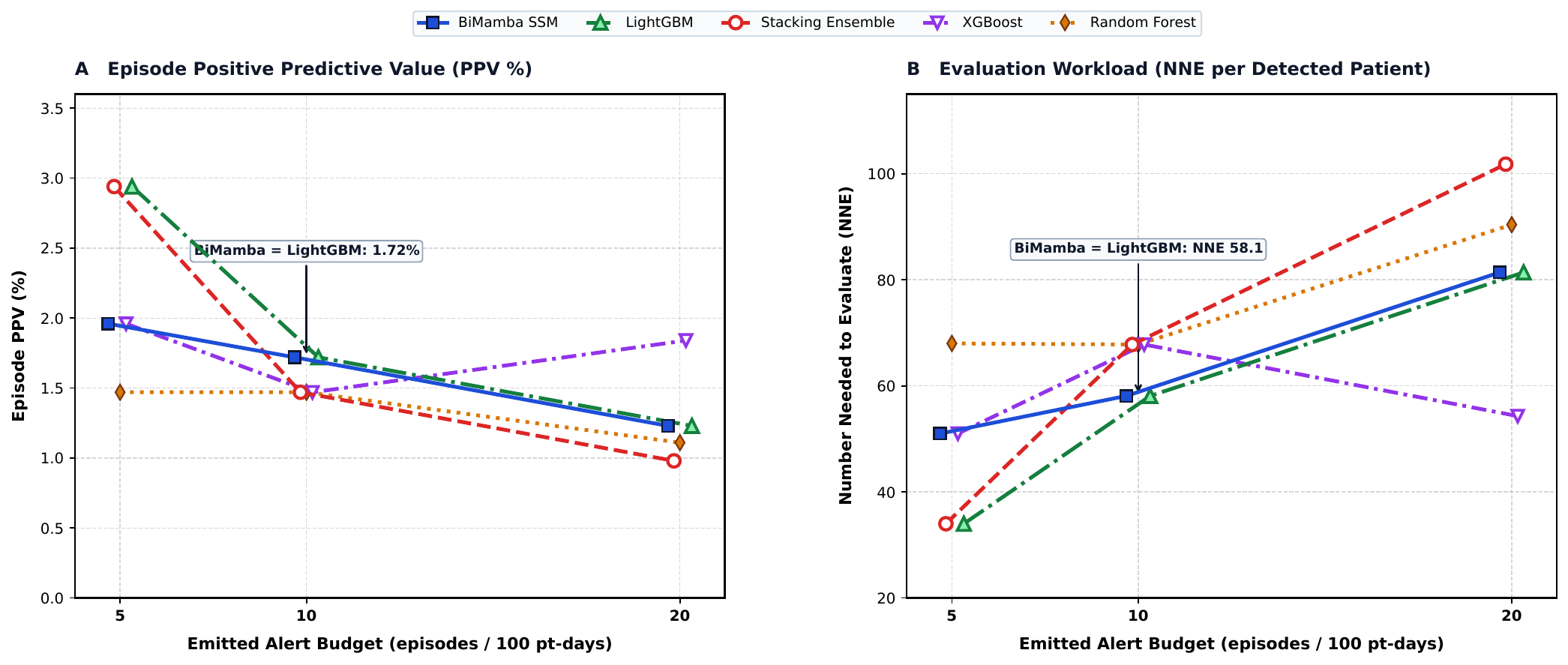}
    \caption{\textbf{Operational Alert-Budget Performance Frontier.} Panel A displays episode-level positive predictive value (PPV \%) across prespecified alert budgets. Panel B displays the Number Needed to Evaluate (NNE) per detected patient under a 12-hour alert suppression rule. Lines connect discrete prespecified operating budgets (5, 10, and 20 emitted episodes per 100 patient-days) for a representative 5-model subset; complete 8-model results, bootstrap confidence intervals, and boundary-degenerate notes are reported in Table~\ref{tab:table3}. BiMamba SSM and LightGBM have coincident operating points at budgets of 10 and 20 episodes per 100 surveillance patient-days. \textit{Alt-text:} Two-panel plot showing PPV (Panel A) and evaluation workload per detected patient (Panel B) across alert budgets of 5, 10, and 20 episodes/100 patient-days for 5 models under 12h alert suppression.}
    \label{fig:frontiers}
\end{figure*}

\subsection{Observed Burden--Detection Trade-Off Under This Protocol}
Table~\ref{tab:table3} and Figure~\ref{fig:frontiers} demonstrate the observed trade-off under the prespecified alert-budget scenarios: bedside detection yield is constrained by alert-rate limits. Alerts were selected across the full canonical surveillance stream (4,070.8 patient-days; 97,700 windows across all 8,254 test stays); $C_i$ was used only retrospectively to adjudicate advance-warning timing ($t_{\mathrm{first}, i} + \delta \le T_{\mathrm{susp}, i}$ for sepsis cases), rather than excluding observations prior to alert selection. Retaining control stays with prior antimicrobial orders in the alert pool simulates an unconstrained clinical screening deployment; in live practice, suppressing alerts on patients already receiving broad-spectrum antimicrobials would be an operational deployment option that prevents treated controls from consuming alert capacity.

At an emitted workload of 10 alert episodes per 100 patient-days ($K=407$ emitted episodes across 4,070.8 patient-days), episode-level PPV across all 8 models ranged from 0.98\% to 1.72\%, corresponding to 58.1 to 101.8 simulated alert evaluations per detected patient ($\text{NNE}$). BiMamba SSM and LightGBM achieved the highest PPV at 1.72\% (95\% CI: 0.49--2.95\%; 7 detected cases out of 150 eligible; NNE = 58.1, 95\% CI: 33.9--203.5; covered sensitivity 4.64\%; population yield 1.72\%). Stacking Ensemble, XGBoost, and Random Forest detected 6 cases each (PPV 1.47\%, NNE = 67.8); Mask-Aware Transformer and Clinical Transformer detected 5 cases each (PPV 1.23\%, NNE = 81.4); and L2-Logistic Regression detected 4 cases (PPV 0.98\%, NNE = 101.8). At 20 episodes/100 pt-days, XGBoost detected 15 patients (NNE = 54.3) and Mask-Aware Transformer detected 14 patients (NNE = 58.1). In this sample, horizon-correct alerts and alerts satisfying the two-hour pre-suspicion margin ($t_{\mathrm{first}, i} + 2\text{h} \le T_{\mathrm{susp}, i}$) were identical across all models (7 of 7 for BiMamba SSM), occurring before suspicion ($T_{\mathrm{susp}}$) rather than earliest prescribing ($T_{\mathrm{Rx,start}}$).

Of the 407 emitted alerts for BiMamba SSM, 54 fired on sepsis stays (7 timely within $(0, 6]\text{h}$, only 2/7 preceding $T_{\mathrm{Rx,antimicrobial}}$; 47 premature $>6\text{h}$ prior to onset: 6 on covered stays [$V=1$], 41 on late-onset stays [$V=0$]) and 353 on control stays. Crucially, against Section S1.5 24-class systemic antimicrobial exposure, 234 control alerts (57.5\% of all alerts; 66.3\% of control false alarms) fired on pre-treated controls ($T_{\mathrm{Rx,antimicrobial}} \le 19\text{h}$), 32 fired on controls initiating antimicrobials after hour 19 (31 after the alert), and 87 fired on untreated controls ($234 + 32 + 87 = 353$). Across models, pre-treated controls ($\le 19\text{h}$) consumed 52.3\% (Stacking Ensemble; 213/407) to 59.7\% ($L_2$-Logistic Regression; 243/407; LightGBM 222/407 [54.5\%]) of all alerts, representing 57.4\% (Baseline Transformer; 214/373) to 66.3\% (BiMamba SSM; 234/353) of false alarms. These counts describe retrospective alert occupancy; prospective suppression would require verified active administration records rather than date-coarsened orders to avoid silencing true cases. Real-time effects on volume, detection, and safety were not prospectively evaluated.

\begin{table*}[t]
\centering
\fontsize{5.8pt}{6.9pt}\selectfont
\renewcommand{\arraystretch}{0.92}
\setlength{\tabcolsep}{1.8pt}
\caption{\textbf{Operational Burden-Matched Alert Frontiers Under 12h Refractory Suppression.} Evaluated under Procedure B with exposure recomputation and first-emitted-alert timing verification.}
\label{tab:table3}
\begin{tabular*}{\textwidth}{@{\extracolsep{\fill}}llccccccc@{}}
\toprule
\textbf{Budget} & \textbf{Model Architecture} & \textbf{Cutoff ($\tau$)} & \textbf{Alerts ($K$)} & \textbf{Episode PPV \% [95\% CI]} & \textbf{Det ($N$)} & \textbf{Sens. Cov \%} & \textbf{Yield \%} & \textbf{NNE [95\% CI]} \\
\midrule
\textbf{5.0 ep / 100 pt-d} & Stacking Ensemble & 0.0145 & 204 & 2.94 (0.98--5.88)\% & 6 & 3.97 (1.31--7.65)\% & 1.47 (0.49--2.86)\% & 34.0 (17.0--102.0) \\
 & LightGBM & 0.0117 & 204 & 2.94 (0.98--5.39)\% & 6 & 3.97 (1.26--7.10)\% & 1.47 (0.47--2.61)\% & 34.0 (18.5--102.0) \\
 & BiMamba SSM & 0.0187 & 204 & 1.96 (0.49--4.45)\% & 4 & 2.65 (0.65--6.20)\% & 0.98 (0.24--2.31)\% & 51.0 (22.5--204.0) \\
 & XGBoost & 0.0122 & 204 & 1.96 (0.49--3.94)\% & 4 & 2.65 (0.63--5.63)\% & 0.98 (0.23--2.09)\% & 51.0 (25.4--204.0) \\
 & Random Forest & 0.0177 & 204 & 1.47 (0.00--3.45)\% & 3 & 1.99 (0.00--4.49)\% & 0.74 (0.00--1.70)\% & 68.0 (29.0--$\infty$) \\
 & Clinical Transformer & 0.0101 & 204 & 0.98 (0.00--2.46)\% & 2 & 1.32 (0.00--3.50)\% & 0.49 (0.00--1.27)\% & 102.0 (40.6--$\infty$) \\
 & Logistic Regression & 0.0103 & 204 & 0.98 (0.00--2.94)\% & 2 & 1.32 (0.00--3.85)\% & 0.49 (0.00--1.45)\% & 102.0 (34.0--$\infty$) \\
 & Mask-Aware Transformer & 0.0120 & 204 & 0.00 (0.00--0.00)\%$^*$ & 0 & 0.00 (0.00--0.00)\%$^*$ & 0.00 (0.00--0.00)\%$^*$ & Undefined ($\infty$) \\
\midrule
\textbf{10.0 ep / 100 pt-d} & BiMamba SSM & 0.0165 & 407 & 1.72 (0.49--2.95)\% & 7 & 4.64 (1.33--8.16)\% & 1.72 (0.49--2.93)\% & 58.1 (33.9--203.5) \\
 & LightGBM & 0.0110 & 407 & 1.72 (0.49--2.95)\% & 7 & 4.64 (1.38--7.74)\% & 1.72 (0.49--2.89)\% & 58.1 (33.9--203.5) \\
 & Stacking Ensemble & 0.0131 & 407 & 1.47 (0.25--2.46)\% & 6 & 3.97 (0.70--6.98)\% & 1.47 (0.26--2.54)\% & 67.8 (40.7--407.0) \\
 & XGBoost & 0.0114 & 407 & 1.47 (0.49--2.94)\% & 6 & 3.97 (1.32--7.65)\% & 1.47 (0.49--2.85)\% & 67.8 (34.0--203.5) \\
 & Random Forest & 0.0158 & 407 & 1.47 (0.49--2.70)\% & 6 & 3.97 (1.26--7.29)\% & 1.47 (0.47--2.70)\% & 67.8 (37.0--204.0) \\
 & Mask-Aware Transformer & 0.0110 & 407 & 1.23 (0.25--2.46)\% & 5 & 3.31 (0.74--6.67)\% & 1.23 (0.26--2.48)\% & 81.4 (40.7--407.0) \\
 & Clinical Transformer & 0.0094 & 407 & 1.23 (0.25--2.46)\% & 5 & 3.31 (0.68--6.38)\% & 1.23 (0.25--2.37)\% & 81.4 (40.7--407.0) \\
 & Logistic Regression & 0.0095 & 407 & 0.98 (0.25--1.97)\% & 4 & 2.65 (0.59--5.51)\% & 0.98 (0.23--2.07)\% & 101.8 (50.8--408.0) \\
\midrule
\textbf{20.0 ep / 100 pt-d} & XGBoost & 0.0105 & 814 & 1.84 (0.98--2.70)\% & 15 & 9.93 (5.26--14.47)\% & 3.68 (1.87--5.29)\% & 54.3 (37.0--101.9) \\
 & Mask-Aware Transformer & 0.0099 & 814 & 1.72 (0.74--2.58)\% & 14 & 9.27 (4.54--13.77)\% & 3.43 (1.59--5.19)\% & 58.1 (38.8--135.7) \\
 & Logistic Regression & 0.0088 & 814 & 1.35 (0.49--2.09)\% & 11 & 7.28 (2.74--11.11)\% & 2.70 (0.99--4.18)\% & 74.0 (47.8--203.7) \\
 & BiMamba SSM & 0.0142 & 814 & 1.23 (0.49--2.09)\% & 10 & 6.62 (3.07--10.89)\% & 2.45 (1.05--4.10)\% & 81.4 (47.9--203.2) \\
 & LightGBM & 0.0105 & 814 & 1.23 (0.61--2.09)\% & 10 & 6.62 (3.11--11.04)\% & 2.45 (1.15--4.10)\% & 81.4 (47.9--163.0) \\
 & Random Forest & 0.0131 & 814 & 1.11 (0.49--1.85)\% & 9 & 5.96 (2.70--9.68)\% & 2.21 (0.96--3.69)\% & 90.4 (54.2--203.7) \\
 & Stacking Ensemble & 0.0115 & 814 & 0.98 (0.37--1.72)\% & 8 & 5.30 (2.04--9.15)\% & 1.96 (0.74--3.43)\% & 101.8 (58.1--271.3) \\
 & Clinical Transformer & 0.0088 & 814 & 0.86 (0.25--1.48)\% & 7 & 4.64 (1.51--8.18)\% & 1.72 (0.52--3.04)\% & 116.3 (67.8--407.0) \\
\bottomrule
\end{tabular*}
\vspace{0.2em}
\raggedright
\scriptsize
$^*$At zero observed detections, the empirical percentile-bootstrap interval was degenerate at zero. This does not establish zero population detection probability. NNE intervals were derived by exact reciprocal transformation from unrounded bootstrap $\text{PPV}_b = 100 \cdot N_{\text{det},b} / K_b$ under dynamically recomputed exposure $E_b$ and budget $K_b = \operatorname{round}(q \cdot E_b / 100)$. Covered sensitivity and population yield denominators ($N_{V,b} = \sum_{i \in b} V_i$ and $N_{S,b} = \sum_{i \in b} S_i$) are recomputed dynamically within each resample, reflecting patient-cluster sampling variability. In this observed sample, horizon-correct detections and detections satisfying the two-hour pre-suspicion proxy-timing margin ($t_{\mathrm{first}, i} + 2\text{h} \le T_{\mathrm{susp}, i}$) were identical across all models and operating points.
\end{table*}

\subsection{Two-Axis Subgroup and Timestamp Uncertainty Matrix}
\begin{table*}[t]
\centering
\fontsize{5.4pt}{6.5pt}\selectfont
\renewcommand{\arraystretch}{0.90}
\setlength{\tabcolsep}{0.8pt}
\caption{\textbf{Two-Axis Subgroup and Timestamp Uncertainty Matrix.} Opportunity bounds conditional on fixed operational Sepsis-3 timestamps and surveillance coverage. \textit{Note:} Subgroup Bounds denote $[O^{\mathrm{def}}, O^{\mathrm{poss}}] / \text{Total}(N)$ within each onset stratum. For All Incident Sepsis-3, within-covered bounds ($[O^{\mathrm{def}}, O^{\mathrm{poss}}] / \text{Covered}[V=1]$) are $[150, 151]/151 = [99.3\%, 100.0\%]$ for MetaVision $T_{\mathrm{susp}}$, $[68, 111]/151 = [45.0\%, 73.5\%]$ for MetaVision Earliest Rx, $[153, 252]/337 = [45.40\%, 74.78\%]$ for Broad Historical MIMIC-III, and $[64, 65]/120 = [53.33\%, 54.17\%]$ for MIMIC-IV v3.1 (69.61\% eMAR-confirmed, 0 eMAR indet.; 21.93\% \texttt{prescriptions} fallback, 1 indet.; 8.46\% $T_{\mathrm{susp}}$ fallback).}
\label{tab:table4}
\resizebox{\textwidth}{!}{\begin{tabular*}{\textwidth}{@{\extracolsep{\fill}}llcccccccc@{}}
\toprule
\textbf{Cohort \& Timestamp Source} & \textbf{Sepsis Onset Category} & \textbf{Total ($N$)} & \textbf{Covered ($V=1$)} & \textbf{Def. Elig ($O^{\mathrm{def}}$)} & \textbf{Point ($O^{\mathrm{point}}$)} & \textbf{Indet ($O^{\mathrm{indet}}$)} & \textbf{Poss ($O^{\mathrm{poss}}$)} & \textbf{Subgroup Bounds} & \textbf{Contribution to Cohort} \\
\midrule
\textbf{MetaVision Prospective-Replay} & Early Incident ($\le 24\text{h}$) & 47 & 47 (100.0\%) & 47 & 47 & 0 & 47 & [100.0\%, 100.0\%] & [47, 47] / 408 (11.5\%) \\
\textit{(Primary Benchmark: Suspicion Anchor $T_{\mathrm{susp}}$)} & Intermediate (24--48h) & 156 & 104 (66.7\%) & 103 & 103 & 1 & 104 & [66.0\%, 66.7\%] & [103, 104] / 408 (25.2--25.5\%) \\
 & Late Incident ($>48\text{h}$) & 205 & 0 (0.0\%) & 0 & 0 & 0 & 0 & [0.0\%, 0.0\%] & 0 / 408 (0.0\%) \\
 & \textbf{All Incident Sepsis-3} & \textbf{408} & \textbf{151 (37.0\%)} & \textbf{150} & \textbf{150} & \textbf{1} & \textbf{151} & \textbf{[36.8\%, 37.0\%]} & \textbf{[150, 151] / 408 (36.8--37.0\%)} \\
\midrule
\textbf{MetaVision Sensitivity: Earliest Rx} & Early Incident ($\le 24\text{h}$) & 47 & 47 (100.0\%) & 27 & 27 & 16 & 43 & [57.4\%, 91.5\%] & [27, 43] / 408 (6.6--10.5\%) \\
\textit{(Pre-Exposure Sensitivity: 24-Class $T_{\mathrm{Rx,start}}$)} & Intermediate (24--48h) & 156 & 104 (66.7\%) & 41 & 41 & 27 & 68 & [26.3\%, 43.6\%] & [41, 68] / 408 (10.0--16.7\%) \\
 & Late Incident ($>48\text{h}$) & 205 & 0 (0.0\%) & 0 & 0 & 0 & 0 & [0.0\%, 0.0\%] & [0, 0] / 408 (0.0\%) \\
 & \textbf{All Incident Sepsis-3} & \textbf{408} & \textbf{151 (37.0\%)} & \textbf{68} & \textbf{68} & \textbf{43} & \textbf{111} & \textbf{[16.7\%, 27.2\%]} & \textbf{[68, 111] / 408 (16.7--27.2\%)} \\
\midrule
\textbf{Broad Historical MIMIC-III} & Early Incident ($\le 24\text{h}$) & 2,641 & 102 (3.9\%) & 50 & 50 & 42 & 92 & [1.89\%, 3.48\%] & [50, 92] / 3,581 (1.40--2.57\%) \\
\textit{(Date-Level 24-Class Proxy: $T_{\mathrm{Rx,start}}$)} & Intermediate (24--48h) & 361 & 235 (65.1\%) & 103 & 103 & 57 & 160 & [28.53\%, 44.32\%] & [103, 160] / 3,581 (2.88--4.47\%) \\
 & Late Incident ($>48\text{h}$) & 579 & 0 (0.0\%) & 0 & 0 & 0 & 0 & [0.00\%, 0.00\%] & [0, 0] / 3,581 (0.00\%) \\
 & \textbf{All Incident Sepsis-3} & \textbf{3,581} & \textbf{337 (9.4\%)} & \textbf{153} & \textbf{153} & \textbf{99} & \textbf{252} & \textbf{[4.27\%, 7.04\%]} & \textbf{[153, 252] / 3,581 (4.27--7.04\%)} \\
\midrule
\textbf{MIMIC-IV v3.1 Incident Sepsis} & Early Incident ($\le 24\text{h}$) & 1,236 & 34 (2.8\%) & 20 & 20 & 0 & 20 & [1.62\%, 1.62\%] & [20, 20] / 1,596 (1.25\%) \\
\textit{(eMAR Confirmed 69.6\% + Fallback)} & Intermediate (24--48h) & 164 & 86 (52.4\%) & 44 & 44 & 1 & 45 & [26.83\%, 27.44\%] & [44, 45] / 1,596 (2.76--2.82\%) \\
 & Late Incident ($>48\text{h}$) & 196 & 0 (0.0\%) & 0 & 0 & 0 & 0 & [0.00\%, 0.00\%] & [0, 0] / 1,596 (0.00\%) \\
 & \textbf{All Incident Sepsis-3} & \textbf{1,596} & \textbf{120 (7.5\%)} & \textbf{64} & \textbf{64} & \textbf{1} & \textbf{65} & \textbf{[4.01\%, 4.07\%]} & \textbf{[64, 65] / 1,596 (4.01--4.07\%)} \\
\bottomrule
\end{tabular*}}
\end{table*}

Table~\ref{tab:table4} presents the cross-tabulation of Sepsis Onset Timing against Treatment Proxy Timing. Because MIMIC-III prescription start dates (\texttt{prescriptions.\allowbreak startdate}) lack time of day, order initiation is evaluated both under declared point assignment (midnight $a_i$) and under calendar-day intervals $[a_i, b_i) = [\text{midnight}, \text{next midnight})$. For stay $i$, let minute-resolved culture charttime be $c_i$, coarsened prescription interval be $[a_i, b_i)$, and pre-onset evaluation windows be $P_i = \{ t \in \mathcal{T}_i : 0 < T_{\mathrm{S3}, i} - t \le H \}$. Under the infection-suspicion anchor $T_{\mathrm{susp}, i} = \min(A_i, c_i)$ with unobserved $A_i \in [a_i, b_i)$, the attainable set $\mathcal{C}_i$ of $T_{\mathrm{susp}, i}$ is $\{c_i\}$ if $c_i < a_i$, $[a_i, c_i]$ if $a_i \le c_i < b_i$, and $[a_i, b_i)$ if $c_i \ge b_i$. Because $C_i = c_i$ is attained whenever $A_i \ge c_i$, the upper endpoint is closed when $a_i \le c_i < b_i$. Definite opportunity requires $t + \delta \le \min(A_i, c_i)$ for all $A_i \in [a_i, b_i)$, holding if and only if $t + \delta \le a_i$ and $t + \delta \le c_i$:
\begin{equation}
O_i^{\mathrm{def}}(\delta) = \mathbf{1} \bigl\{ \exists t \in P_i : t + \delta \le a_i \;\land\; t + \delta \le c_i \bigr\}
\end{equation}
Possible opportunity requires $t + \delta \le \min(A_i, c_i)$ for at least one $A_i \in [a_i, b_i)$, which holds if and only if $t + \delta < b_i$ and $t + \delta \le c_i$:
\begin{equation}
O_i^{\mathrm{poss}}(\delta) = \mathbf{1} \bigl\{ \exists t \in P_i : t + \delta < b_i \;\land\; t + \delta \le c_i \bigr\}
\end{equation}
For the earliest prescription proxy alone ($T_{\mathrm{Rx,start}}$):
\begin{equation}
\begin{aligned}
O_i^{\mathrm{def}}(\delta) &= \mathbf{1} \bigl\{ \exists t \in P_i : t + \delta \le a_i \bigr\}, \\
O_i^{\mathrm{poss}}(\delta) &= \mathbf{1} \bigl\{ \exists t \in P_i : t + \delta < b_i \bigr\}
\end{aligned}
\end{equation}
Stays with $O_i^{\mathrm{def}} = 0$ but $O_i^{\mathrm{poss}} = 1$ are indeterminate ($O_i^{\mathrm{indet}} = 1$). All indicators strictly satisfy $O_i^{\mathrm{def}} \le O_i^{\mathrm{point}} \le O_i^{\mathrm{poss}}$ and $O_i^{\mathrm{poss}} = O_i^{\mathrm{def}} + O_i^{\mathrm{indet}}$, with $O_i^{\mathrm{def}} \equiv O_i^{\mathrm{point}}$ by construction because midnight point assignment $a_i = \inf [a_i, b_i)$. Importantly, these opportunity bounds are strictly conditional on fixed operational Sepsis-3 timestamps and surveillance coverage; they do not propagate counterfactual antibiotic timings through the upstream phenotype (which could alter qualifying pairs, baseline SOFA, onset, or coverage).

Opportunity depended strongly on the selected clinical-process anchor. Under the infection-suspicion anchor ($T_{\mathrm{susp}}$), 150 of 151 covered stays (99.3\% within-covered; 36.8\% of total incident sepsis) had decision bins satisfying the definite opportunity condition under declared midnight point assignment $a_i$. Across the calendar-day interval, exactly 150 stays satisfy $O_i^{\mathrm{def}} = 1$, with only 1 indeterminate stay ($O_i^{\mathrm{indet}} = 1$), bounding opportunity between 36.8\% and 37.0\% ($[150, 151]/408$; $[99.3\%, 100.0\%]$ within-covered). In contrast, under the filtered 24-class earliest prescription-start proxy ($T_{\mathrm{Rx,start}}$), 68 covered stays had definite opportunity ($O_i^{\mathrm{def}} = 1$), with 43 indeterminate stays ($O_i^{\mathrm{indet}} = 43$) and 40 definitely ineligible, establishing bounds $[16.7\%, 27.2\%]$ ($[68, 111]/408$; $[45.0\%, 73.5\%]$ within-covered). In broad historical MIMIC-III ($N=3,581$), intervals generate 153 definitely eligible stays, 99 indeterminate stays, and 252 possibly eligible stays ($[153, 252]/337 = [45.40\%, 74.78\%]$ within-covered; whole-cohort bounds $[4.27\%, 7.04\%]$ [$[153, 252]/3,581$]), while MIMIC-IV v3.1 ($N=1,596$; 69.61\% eMAR-confirmed, 0 eMAR indet.) yields $[64, 65]/1,596 = [4.01\%, 4.07\%]$ ($[53.33\%, 54.17\%]$ within-covered). The 150/151 result under $T_{\mathrm{susp}}$ does not prove pre-treatment warning, whereas evaluating filtered $T_{\mathrm{Rx,start}}$ exposes wide calendar-day uncertainty (up to 28.5 percentage points in covered MetaVision stays) unless resolved with physical eMAR administration records.

\subsection{Cumulative Population Coverage Decomposition}
\begin{figure}[t]
    \centering
    \includegraphics[width=0.98\columnwidth]{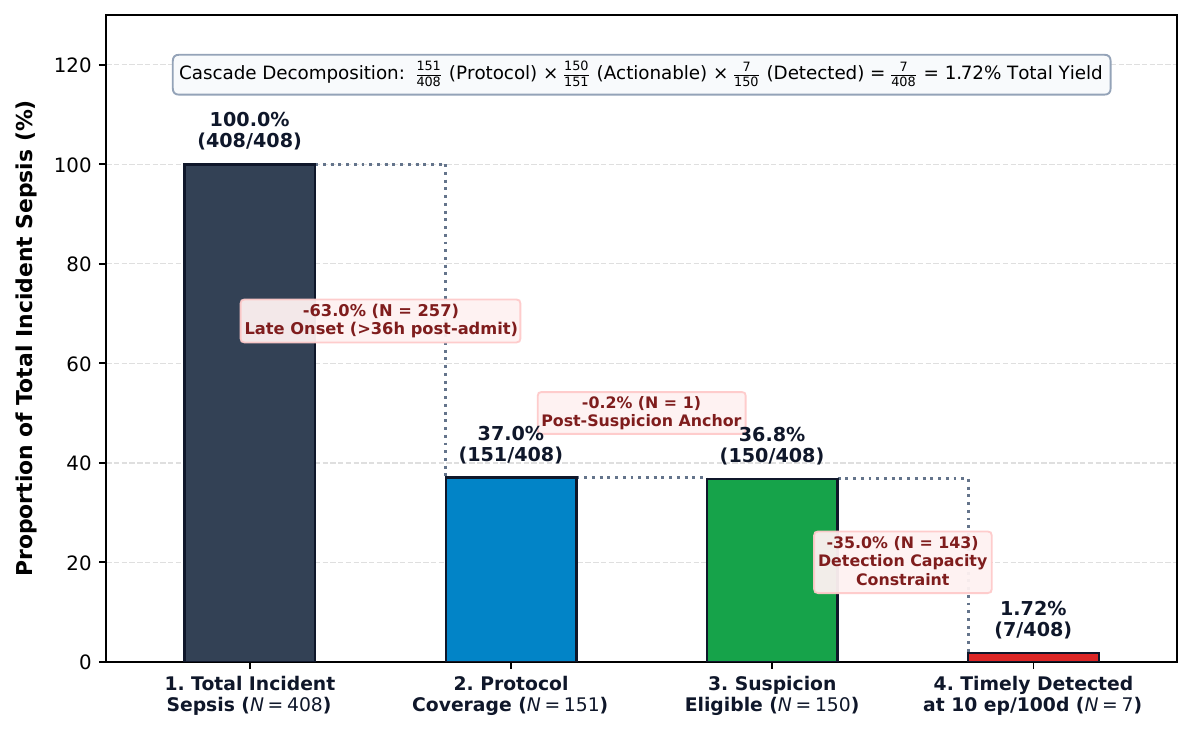}
    \caption{\textbf{Cumulative Population Coverage and Alert Detection Cascade.} Stepwise patient attrition across the evaluation cascade: from 408 incident sepsis stays ($100.0\%$), to surveillance protocol coverage ($N=151$, $37.0\%$, with $63.0\%$ onset $>36\mathrm{h}$), retrospective suspicion-anchor eligibility ($N=150$, $36.8\%$, governed by lookback flooring), and timely detection under an operational budget of 10 episodes/100 patient-days ($N=7$, $1.72\%$). \textit{Alt-text:} Four-stage bar chart showing patient opportunity attrition from total incident sepsis (408 patients) to surveillance coverage (151 patients, 37.0\%), suspicion-anchor eligibility (150 patients, 36.8\%), and timely model-alert policy detection (7 patients, 1.72\%).}
    \label{fig:decomp}
\end{figure}

Figure~\ref{fig:decomp} illustrates the four-stage cumulative population coverage decomposition ($S \to V \to O \to D$):
\[
\frac{|V=1|}{|S=1|} \times \frac{|O=1|}{|V=1|} \times \frac{|D=1|}{|O=1|} = \frac{151}{408} \times \frac{150}{151} \times \frac{7}{150} = \frac{7}{408} = 1.72\%
\]
\begin{enumerate}
    \setlength{\itemsep}{0pt}
    \setlength{\parsep}{0pt}
    \setlength{\parskip}{0pt}
    \item \textbf{Surveillance Truncation ($151/408 = 37.0\%$):} 63.0\% of sepsis patients develop onset after hour 36, outside the prespecified second-day surveillance protocol.
    \item \textbf{Suspicion-Anchor Eligibility ($150/151 = 99.3\%$):} Of the 151 covered stays, 150 had at least one horizon-positive decision time at or before the retrospective suspicion anchor ($T_{\mathrm{susp}}$) [149 of 151 (98.7\%) under a 2-hour pre-suspicion margin]. Together, surveillance coverage and suspicion-anchor eligibility impose a theoretical population ceiling of $150/408 = 36.76\%$.
    \item \textbf{Model-Alert Policy Detection ($7/150 = 4.67\%$):} At 10 alert episodes/100 patient-days ($K=407$), an oracle ranking policy could theoretically detect all 150 eligible patients (PPV $150/407 = 36.86\%$). Under the empirical score ranking of BiMamba SSM with 12-hour alert suppression, the model detects 7 distinct patients (4.67\% of anchor-eligible stays; 4.64\% of covered stays [7/151]; 1.72\% whole-population yield [7/408]; NNE = 58.1). The low observed yield reflects performance of the tested score-and-first-alert policies within the restricted surveillance protocol, rather than a budget-imposed ceiling near 2\%.
\end{enumerate}

\section{Discussion}
This investigation characterizes the operational trade-offs governing machine learning early warning for sepsis in ICU surveillance:
\begin{enumerate}
    \setlength{\itemsep}{0pt}
    \setlength{\parsep}{0pt}
    \setlength{\parskip}{0pt}
    \item \textbf{Anchor Selection Governs Discrimination and Evaluability:} The canonical surveillance analysis quantified population coverage and emitted-alert yield, while uniform suspicion censoring ($\mathcal{R}_0$) produced minor shifts ($\Delta\text{AUROC} = +0.0107$). Under uniform censoring on filtered 24-class antimicrobial initiation ($\mathcal{R}_0^{\mathrm{Rx}}$: 4,548 active stays, 68 covered sepsis stays, 279 positive windows), deep sequential models lost their canonical AUROC advantage over Random Forest (BiMamba 0.6158, Mask-Aware Transformer 0.5574 vs.\ Random Forest 0.6308).
    \item \textbf{Detection Yield Is Constrained by Workload and Prevalence:} AUROC values near 0.63--0.64 are modest. At 10 emitted episodes per 100 evaluation-bin patient-days, PPV ranged from 0.98\% to 1.72\% (NNE 58.1--101.8; population-level yield 1.72\% [7/408]), while pre-treated controls consumed 52.3\%--59.7\% of all alerts.
    \item \textbf{Surveillance Protocol Coverage Explains Unreached Cases:} Under the evaluated second-day protocol, 63.0\% of incident cases develop onset after the monitoring window terminates, preventing multi-hour warning.
\end{enumerate}

\subsection{Distinguishing Care-Process Forecasting from Sepsis Anticipation}
Forecasting antibiotic initiation and anticipating sepsis represent distinct prediction tasks. When benchmarks predict antibiotic initiation across all patients, they evaluate care-process forecasting (predicting clinician ordering behavior, including prophylactic prescribing in non-septic patients) rather than physiological sepsis anticipation. For the sepsis-anticipation estimand considered here, evaluations retain the physiological sepsis outcome while evaluating eligibility relative to clinical-process anchors; replacing the disease outcome with treatment receipt evaluates an entirely different estimand.

Clinician-vignette studies address when clinicians judge treatment appropriate~\cite{weissman2024sepsis}; our analysis addresses predictive performance relative to operational EHR proxies. These are complementary questions, and proxy precedence does not establish clinical appropriateness. Furthermore, while changes under uniform suspicion censoring ($\mathcal{R}_0$) were modest, restricting uniformly to pre-antimicrobial windows ($\mathcal{R}_0^{\mathrm{Rx}}$) eliminated the canonical advantage of deep sequence models, and differences in outcome construction, population selection, timestamp precision, and clinical-action definitions preclude direct replication of Dutta et al.'s order-based sensitivity analysis~\cite{dutta2026performance}. Recently, van der Vegt et al.~\cite{vandervegt2026novel} demonstrated that conventional discrimination metrics fail to account for alert timing relative to clinical events and proposed balancing predictive accuracy, alert burden, and clinical utility across decision thresholds. Clinical utility ultimately depends on alert acceptance, review feasibility, and actionable treatments~\cite{ancker2017effects,henry2022factors}; our simulated evaluation burden (NNE) does not measure clinician adoption or therapeutic efficacy directly~\cite{paine2016systematic}.

\subsection{Limitations}
The analysis estimates operating characteristics in a selected ICU cohort rather than clinical effectiveness. Conditioning surveillance entry at $t=19\text{h}$ excludes patients developing sepsis prior to surveillance entry ($0 < T_{\text{S3}} \le 19\text{h}$, $N=1,478$), restricting findings to mid-stay surveillance rather than early triage; meanwhile, the upstream window generator allocated $\min(12, \lfloor\text{LOS}\rfloor)$ bins across stays with $\text{LOS} \ge 4\text{h}$ excl.\ CSRU (right-censoring 725 bins in 180 controls with $\text{LOS} < 12\mathrm{h}$ and forward-filling when $\text{LOS} < 30\mathrm{h}$), though sensitivity analysis restricting to $\text{LOS} \ge 30\mathrm{h}$ ($N=5,231$ stays, $62,149$ windows) confirmed identical rankings and conclusions. Additionally, differential surveillance lengths between right-censored covered sepsis cases (mean 7.87 hourly bins, vs 10.47 across all sepsis stays) and controls (mean 11.91 bins across all controls; 12 bins for uncensored controls) can introduce multiple-testing duration bias under peak-score aggregation ($\max_t s_i(t)$), as characterized by Do et al.~\cite{do2026continuous}. Burden-matched cutoffs were derived retrospectively from evaluated score trajectories, and identifier-based selection was required for tied boundary scores; the frontier does not represent a prospectively locked policy or guarantee a specified alert rate in online streaming deployment.

Temporal precision also constrains pre-treatment opportunity assessment: while MetaVision records minute-resolved intravenous infusions in \texttt{inputevents\_mv}, legacy sepsis benchmarks standardly extract \texttt{prescriptions.startdate} to capture ward and oral orders. Among the 151 surveillance-covered sepsis stays, filtered 24-class $T_{\mathrm{Rx,start}}$ yields 68 definitely eligible, 43 indeterminate, and 40 definitely ineligible stays ($[45.0\%, 73.5\%]$ within-covered opportunity bounds; $[16.7\%, 27.2\%]$ cohort-wide). Even in MIMIC-IV v3.1 eMAR verification, \texttt{emar\_detail.route} was missing in 79.5\% ($25,429/31,975$) of antimicrobial administrations and 30.39\% of stays required tracked fallback to \texttt{prescriptions.csv.gz} (21.93\%) or $T_{\mathrm{susp}}$ (8.46\%). The study did not measure clinician response, review duration, treatment changes, alarm fatigue, or patient outcomes; NNE therefore represents a simulated evaluation count rather than measured clinical workload. Alarm-reduction interventions may suppress both nonactionable and clinically important signals; our evaluation interval cannot establish the safety or optimal duration of refractory suppression during sustained surveillance~\cite{paine2016systematic}. Furthermore, our benchmark evaluated continuous multivariate ML models and omitted discrete integer scores (qSOFA, NEWS2), whose tie-dominated step functions resist continuous budget tuning, reflecting scope boundaries rather than ML superiority. Finally, our findings possess two distinct epistemic dimensions: the floor-discretization proof ($G_i = 24\mathrm{h} + h\,\operatorname{frac}(x_i) < 25\mathrm{h}$) holds identically in any healthcare system applying discrete lookback flooring, and persists in modern MIMIC-IV v3.1 ($22.24\%$, $355/1,596$); conversely, the empirical detection yields (1.72\%) and alarm burdens reflect this specific cohort, EHR era transition (CareVue to MetaVision), and protocol schedule, where multi-center studies with eMAR and fallback tracking remain necessary to establish their operational prevalence.

\section{Conclusion}
In this restricted ICU cohort, observed detection yield depended on surveillance coverage, baseline discrimination, and emitted-alert policies. Evaluation feasibility and model rankings depended on the reference clock: global discrimination shifted modestly under suspicion censoring ($\mathcal{R}_0$), whereas restricting uniformly to pre-antimicrobial windows ($\mathcal{R}_0^{\mathrm{Rx}}$, 68 covered sepsis stays) eliminated the discriminative advantage of deep sequential models over Random Forest while pre-treated controls consumed over half of all alerts. Early-warning evaluations must transparently identify outcome-dependent evaluation rules, distinguish lookback flooring from biological lead time, report eMAR/fallback provenance, and benchmark under explicit workload constraints.

\vfill\break
{\fontsize{5.8pt}{6.8pt}\selectfont
\noindent\textbf{Ethics Approval and Consent to Participate:} This study was conducted using de-identified data from the MIMIC-III (v1.4) and MIMIC-IV (v3.1) databases, collected at Beth Israel Deaconess Medical Center (BIDMC), Boston, MA. Data collection was approved by the Institutional Review Boards of BIDMC and MIT. The data were de-identified in accordance with HIPAA Safe Harbor standards; informed consent was waived by reviewing IRBs. Access was granted under PhysioNet Credentialed DUA. \textbf{Competing Interests:} The authors declare no competing interests. \quad \textbf{Funding:} None. \quad \textbf{Authors' Contributions:} AS conceived the study, developed the framework, implemented pipelines, performed experiments, and drafted the manuscript. SA provided academic supervision, contributed to methodological design, critically revised the manuscript, and approved the final draft.

\vspace{0.15em}
\noindent\textbf{AI Assistance Disclosure:} Large language model and AI interfaces were used solely for English language text editing, stylistic refinement, and LaTeX typesetting. The authors independently designed and executed all empirical pipelines, models, and bootstrap evaluations, taking full responsibility for the integrity and conclusions of the work.

\vspace{0.15em}
\noindent\textbf{Code and Data Availability:} All analytical pipelines, reproducible evaluation code, mathematical audit scripts, and benchmark model configurations are openly available on GitHub at \url{https://github.com/AlieShayan/Sepsis-Onset-Timing-Paradox} (Release Manifest v2.0.0-reproducibility-audit). De-identified clinical data are available from PhysioNet under the MIMIC-III and MIMIC-IV Data Use Agreements.
}


\vspace{-0.2em}
\begin{thebibliography}{28}
\fontsize{5.8pt}{6.9pt}\selectfont
\setlength{\itemsep}{0pt}
\setlength{\parsep}{0pt}
\setlength{\parskip}{0pt}
\bibitem{singer2016sepsis} Singer M, Deutschman CS, Seymour CW, et al. The Third International Consensus Definitions for Sepsis and Septic Shock (Sepsis-3). \textit{JAMA}. 2016;315(8):801--810. DOI: 10.1001/jama.2016.0287.
\bibitem{seymour2016assessment} Seymour CW, Liu VX, Iwashyna TJ, et al. Assessment of clinical criteria for sepsis: for the Third International Consensus Definitions for Sepsis and Septic Shock (Sepsis-3). \textit{JAMA}. 2016;315(8):762--774. DOI: 10.1001/jama.2016.0288.
\bibitem{evans2021surviving} Evans L, Rhodes A, Alhazzani W, et al. Surviving sepsis campaign: international guidelines for management of sepsis and septic shock 2021. \textit{Intensive Care Med}. 2021;47(11):1181--1247. DOI: 10.1007/s00134-021-06506-y.
\bibitem{kumar2006duration} Kumar A, Roberts D, Wood KE, et al. Duration of hypotension before initiation of effective antimicrobial therapy is the critical determinant of survival in human septic shock. \textit{Crit Care Med}. 2006;34(6):1589--1596. DOI: 10.1097/01.CCM.0000217961.75225.E9.
\bibitem{moor2021early} Moor M, Rieck B, Horn M, et al. Early prediction of sepsis in the ICU using machine learning: a systematic review. \textit{Front Med (Lausanne)}. 2021;8:607952. DOI: 10.3389/fmed.2021.607952.
\bibitem{moor2023predicting} Moor M, Bennett N, Plecko D, et al. Predicting sepsis using deep learning across international sites: a retrospective development and validation study. \textit{EClinicalMedicine}. 2023;62:102124. DOI: 10.1016/j.eclinm.2023.102124.
\bibitem{wang2025methodological} Wang Z, Wang W, Sun C, et al. A methodological systematic review of validation and performance of sepsis real-time prediction models. \textit{npj Digit Med}. 2025;8:190. DOI: 10.1038/s41746-025-01587-1.
\bibitem{cohen2024subtle} Cohen SN, Foster J, Foster P, et al. Subtle variation in sepsis-III definitions markedly influences predictive performance within and across methods. \textit{Sci Rep}. 2024;14:1920. DOI: 10.1038/s41598-024-51989-6.
\bibitem{reyna2020early} Reyna MA, Josef CS, Jeter R, et al. Early prediction of sepsis from clinical data: the PhysioNet/Computing in Cardiology Challenge 2019. \textit{Crit Care Med}. 2020;48(2):210--217. DOI: 10.1097/CCM.0000000000004145.
\bibitem{wong2021external} Wong A, Otles E, Donnelly JP, et al. External validation of a widely implemented proprietary sepsis prediction model in hospitalized patients. \textit{JAMA Intern Med}. 2021;181(8):1065--1070. DOI: 10.1001/jamainternmed.2021.2626.
\bibitem{adams2022prospective} Adams R, Henry KE, Sridharan A, et al. Prospective, multi-site study of patient outcomes after implementation of the TREWS machine learning-based early warning system for sepsis. \textit{Nat Med}. 2022;28(7):1455--1460. DOI: 10.1038/s41591-022-01894-0.
\bibitem{weissman2024sepsis} Weissman GE, Hubbard RA, Himes BE, et al. Sepsis prediction models are trained on labels that diverge from clinician-recommended treatment times. \textit{AMIA Annu Symp Proc}. 2024;2024:1215--1224.
\bibitem{henry2022factors} Henry KE, Adams R, Parent C, et al. Factors driving provider adoption of the TREWS machine learning-based early warning system and its effects on sepsis treatment timing. \textit{Nat Med}. 2022;28(7):1447--1454. DOI: 10.1038/s41591-022-01895-z.
\bibitem{drew2014insights} Drew BJ, Harris P, Zègre-Hemsey JK, et al. Insights into the problem of alarm fatigue with physiologic monitor devices: a comprehensive observational study of consecutive intensive care unit patients. \textit{PLoS One}. 2014;9(10):e110274. DOI: 10.1371/journal.pone.0110274.
\bibitem{ancker2017effects} Ancker JS, Edwards A, Nosal S, et al. Effects of workload, work complexity, and repeated alerts on alert fatigue in a clinical decision support system. \textit{BMC Med Inform Decis Mak}. 2017;17(1):36. DOI: 10.1186/s12911-017-0430-8.
\bibitem{paine2016systematic} Paine CW, Goel VV, Ely E, et al. Systematic review of physiologic monitor alarm characteristics and pragmatic interventions to reduce alarm frequency. \textit{J Hosp Med}. 2016;11(2):136--144. DOI: 10.1002/jhm.2520.
\bibitem{kamran2024evaluation} Kamran F, Tjandra D, Heiler A, et al. Evaluation of sepsis prediction models before onset of treatment. \textit{NEJM AI}. 2024;1(3):AIoa2300032. DOI: 10.1056/AIoa2300032.
\bibitem{dutta2026performance} Dutta S, McMurry R, Tasi MC, et al. Performance of a sepsis prediction model across different sepsis definitions. \textit{JAMA Netw Open}. 2026;9(4):e265599. DOI: 10.1001/jamanetworkopen.2026.5599.
\bibitem{do2026continuous} Do DK, Rockenschaub P, Boie SD, et al. The Impact of Evaluation Strategy on Sepsis Prediction Model Performance Metrics in Intensive Care Data: Retrospective Cohort Study. \textit{J Med Internet Res}. 2026;28:e72083. DOI: 10.2196/72083.
\bibitem{schamoni2019leveraging} Schamoni S, Lindner HA, Schneider-Lindner V, et al. Leveraging implicit expert knowledge for non-circular machine learning in sepsis prediction. \textit{Artif Intell Med}. 2019;100:101725. DOI: 10.1016/j.artmed.2019.101725. PMID: 31607345.
\bibitem{vandervegt2022timing} Goodwin AJ, Eytan D, Dixon W, et al. Timing errors and temporal uncertainty in clinical databases---A narrative review. \textit{Front Digit Health}. 2022;4:932599. DOI: 10.3389/fdgth.2022.932599. PMID: 36060541.
\bibitem{johnson2016mimiciii} Johnson AEW, Pollard TJ, Shen L, et al. MIMIC-III, a freely accessible critical care database. \textit{Sci Data}. 2016;3:160035. DOI: 10.1038/sdata.2016.35.
\bibitem{johnson2023mimiciv} Johnson AEW, Bulgarelli L, Shen L, et al. MIMIC-IV, a freely accessible electronic health record dataset. \textit{Sci Data}. 2023;10:1. DOI: 10.1038/s41597-022-01899-x.
\bibitem{collins2024tripod} Collins GS, Moons KGM, Dhiman P, et al. TRIPOD+AI statement: updated guidance for reporting clinical prediction models that use regression or machine learning methods. \textit{BMJ}. 2024;385:e078378. DOI: 10.1136/bmj-2023-078378.
\bibitem{vonelm2007strobe} von Elm E, Altman DG, Egger M, et al. The Strengthening the Reporting of Observational Studies in Epidemiology (STROBE) statement: guidelines for reporting observational studies. \textit{Lancet}. 2007;370(9596):1453--1457. DOI: 10.1016/S0140-6736(07)61602-X.
\bibitem{gu2023mamba} Gu A, Dao T. Mamba: Linear-time sequence modeling with selective state spaces. In: \textit{First Conference on Language Modeling (COLM)}; 2024.
\bibitem{gu2022efficiently} Gu A, Goel K, Ré C. Efficiently modeling long sequences with structured state spaces. In: \textit{International Conference on Learning Representations (ICLR)}; 2022.
\bibitem{shayan2025enhanced} Shayan A, Afrasiabi S. Enhanced LSTM model for early sepsis prediction using systematic data preprocessing and temporal feature engineering. In: \textit{15th Smart Grid Conference (SGC)}; 2025:1--6. DOI: 10.1109/SGC69320.2025.11372398.
\bibitem{vandervegt2026novel} van der Vegt AH, Campbell VK, Webb R, et al. A novel, standardised approach to balancing effectiveness, efficiency and utility of surveillance AI prediction models for hospitalised patients using sepsis prediction as an exemplar. \textit{J Am Med Inform Assoc}. 2026;33(2):304--315. DOI: 10.1093/jamia/ocaf192.
\end{thebibliography}
\end{document}